\documentclass[11pt]{amsart}

\usepackage[T1]{fontenc}
\usepackage[utf8]{inputenc}

\usepackage[margin=1in]{geometry}
\usepackage{booktabs,tabularx}

\usepackage{csquotes}
\usepackage[USenglish]{babel}

\usepackage{lmodern}
\usepackage{microtype}
\usepackage{mathtools,amsfonts,amsthm,mathrsfs,amssymb}
\mathtoolsset{showonlyrefs}
\usepackage{textcomp}

\usepackage[
  backend=biber,
  sorting=nyt,
  sortcites=true,
  abbreviate=true,
  giveninits=true,
  useprefix=false,
  isbn=false,
  terseinits=true,
  maxbibnames=99,
  maxcitenames=99
]{biblatex}
\usepackage[shortlabels]{enumitem}
\setlist[enumerate]{label=\upshape{(\roman*)}}
\usepackage[vlined]{algorithm2e}
\usepackage[dvipsnames]{xcolor}

\PassOptionsToPackage{
  pdfusetitle,
  colorlinks=true,
  pdfstartview=Fit,
  linkcolor=Blue,
  citecolor=Green,
  urlcolor=WildStrawberry,
  linktoc=page
}{hyperref}
\usepackage{bookmark}
\hypersetup{pdfauthor={Ewan Davies, Brian Tan}}
\usepackage[capitalize,noabbrev]{cleveref}
\usepackage[all]{hypcap}
\AddToHook{cmd/appendix/after}{\crefalias{section}{appendix}}

\newtheorem{theorem}{Theorem}
\newtheorem{lemma}[theorem]{Lemma}

\newtheorem{corollary}[theorem]{Corollary}

\theoremstyle{definition}
\newtheorem{definition}{Definition}
\AddToHook{env/lemma/begin}{\crefalias{theorem}{lemma}}
\AddToHook{env/proposition/begin}{\crefalias{theorem}{proposition}}
\AddToHook{env/corollary/begin}{\crefalias{theorem}{corollary}}

\newcommand{\E}{\mathbb E}
\newcommand{\PP}{\mathbb P}
\newcommand{\lc}{\lambda_{\mathrm c}}
\DeclareMathOperator{\arsinh}{arsinh}
\DeclareMathOperator{\sech}{sech}
\newcommand{\Spin}{\mathsf{Spin}}
\newcommand{\FF}{\mathcal F}
\newcommand{\DD}{\mathcal D}
\DeclareMathOperator{\poly}{poly}

\title{Perfect marginal sampling throughout strict tree uniqueness}
\date{December 11, 2026}

\author[E.\ Davies]{Ewan Davies}
\address{Department of Computer Science, Colorado State University, Fort Collins CO, USA}
\email{research@ewandavies.org}

\author[B.\ Tan]{Brian Tan}
\address{Department of Computer Science, Colorado State University, Fort Collins CO, USA}
\email{Brian.Tan@colostate.edu}

\begin{document}
\begin{abstract}
       We give a novel perfect marginal sampler for the spin of a vertex in the hard-core model.
       On finite graphs of fixed maximum degree \(\Delta\ge3\), the algorithm takes constant expected time for every fixed rational fugacity strictly below the uniqueness threshold on the infinite \(\Delta\)-regular tree.
       The same argument applies to antiferromagnetic two-spin systems with fixed rational parameters in the strict up-to-\(\Delta\) uniqueness region.
       A reduction of Chen, Chen, Liu and Zhang [arXiv:2604.02235] then gives subquadratic approximate counting at fixed relative error throughout these ranges.

       We build on the recursive method of Anand and Jerrum [SIAM J. Comput. 51 (2022), 1280--1295], whose nearest-neighbor sampler takes constant expected time in the smaller Dobrushin uniqueness region.
       The main advance is to compute a deterministic local approximation to each message in the tree recursion and recursively sample a random correction sign in \(\{-1,1\}\).
       The sampler chooses a term of a Taylor series at random, makes an independent recursive call to the corresponding child vertex for each factor in the monomial, and multiplies the returned signs together with a random sign accounting for the coefficient.
       At each nonroot vertex, contraction in the standard potential controls the expected number of recursive calls from the linear terms, and rescaling the message error makes the additional calls from higher orders fit within the contraction gap.
\end{abstract}
\maketitle

\section{Introduction}\label{sec:intro}

For a finite simple graph \(G=(V,E)\), let \(\mathcal I(G)\) be the set of independent sets of \(G\).
For a fugacity parameter \(\lambda>0\), the hard-core model \(\mu_{G,\lambda}\) gives each independent set \(I\) in \(G\) probability \(\mu_{G,\lambda}(I)= \lambda^{|I|}/Z_G(\lambda)\), where \(Z_G(\lambda)=\sum_{J\in\mathcal I(G)}\lambda^{|J|}\) is the partition function.
The spin of a vertex is the indicator of its membership in a given independent set.
We call spin \(1\) occupied and spin \(0\) vacant.
A pinning \(\tau:\Lambda\to\{0,1\}\) prescribes the spins of a subset \(\Lambda\subseteq V\), and is feasible if some independent set extends it.
Write \(\mu^\tau_{G,\lambda}\) for the distribution obtained from the hard-core model \(\mu_{G,\lambda}\) by conditioning on the pinning \(\tau\), and for a vertex \(v\), write \(\mu^\tau_{G,\lambda}(v)\) for the probability that \(v\) gets spin 1 under this conditional distribution.
Since there are only two spins, this probability determines the marginal distribution.
Following Anand and Jerrum's recursive approach to sampling on infinite graphs~\cite{AJ21}, we ask how quickly one can sample a single hard-core spin.
Specifically, we seek a randomized algorithm with constant expected running time that returns a random bit with mean \(\mu^\tau_{G,\lambda}(v)\), uniformly over all finite graphs of maximum degree at most \(\Delta\), feasible pinnings, and vertices \(v\).

For \(\Delta\ge3\), Kelly~\cite{Kel85} derived the threshold \[ \lc(\Delta)=\frac{(\Delta-1)^{\Delta-1}}{(\Delta-2)^\Delta} \] for the hard-core model on the infinite \(\Delta\)-regular tree.
Its Gibbs measure is unique precisely when \(\lambda\le\lc(\Delta)\)~\cite[Prop.~2.5]{Wei06}.
The same threshold governs two algorithmic phenomena on finite graphs of maximum degree \(\Delta\).
The first concerns the complexity of approximating \(Z_G(\lambda)\) and of sampling an independent set from a distribution close to \(\mu_{G,\lambda}\) in total variation.
For fixed \(\lambda<\lc(\Delta)\), Weitz gave a deterministic approximation scheme for counting and a randomized approximate sampler, both running in polynomial time~\cite[Cor.~2.8]{Wei06}.
For fixed \(\lambda>\lc(\Delta)\), Sly and Sun showed that either a randomized polynomial-time approximation scheme for counting or a polynomial-time approximate sampler, even restricted to \(\Delta\)-regular graphs, would imply \(\mathrm{NP}=\mathrm{RP}\)~\cite{SS14}.
Galanis, \v{S}tefankovi\v{c} and Vigoda independently proved counting hardness on graphs of maximum degree \(\Delta\)~\cite[Thm.~1.1]{GSV16}.

The second phenomenon governed by the threshold \(\lc\) is how long a natural local dynamics takes to approach equilibrium.
Each step of Glauber dynamics resamples the spin of a uniformly chosen vertex conditional on its neighbors.
For fixed \(\lambda<\lc(\Delta)\), this Markov chain mixes in \(O(n\log n)\) steps on every \(n\)-vertex graph in the class~\cite{CLV20a}.
Above \(\lc(\Delta)\), the worst-case mixing time is exponential in \(n\) (see the overview in~\cite[Sec.~1]{CCYZ24}).
Our main concern is a different algorithmic question: can we sample the spin of a vertex exactly from its marginal distribution in expected time independent of the size of the graph?
Throughout strict uniqueness, G\"obel, Liu, Manurangsi and Pappik~\cite[Cor.~20]{GLMP24} use rapid mixing to sample a full hard-core configuration exactly in expected \(O(n^2)\) time.
Reading off its spin at \(v\) gives an exact marginal sample in the same time.

Our main result gives a marginal sampler with constant expected running time at every fixed rational fugacity strictly below the threshold.
We use the local access model of Chen, Chen, Liu and Zhang~\cite[Def.~2.2]{CCLZ26} in which the inputs are the essential model parameters (e.g. \(\lambda\) for the hard-core model), a vertex \(v\), and a feasible pinning \(\tau\).
We assume oracle access to neighborhoods in the graph in the form of adjacency lists, and to the spins of pinned vertices.
Each oracle query takes constant time, with vertex identifiers stored in one word.
The recursive algorithm starts at \(v\) and explores neighboring vertices as needed.

\begin{theorem}\label{thm:main}
       Fix \(\Delta\ge3\) and a rational fugacity \(0<\lambda<\lc(\Delta)\).
       Given adjacency list and pinning oracles for any finite graph of maximum degree at most \(\Delta\), any feasible pinning \(\tau\), and a vertex \(v\), there is a randomized algorithm that returns a random bit with mean \(\mu^\tau_{G,\lambda}(v)\).
       Its expected running time and expected number of oracle queries are \(O_{\Delta,\lambda}(1)\), uniformly in the graph, the pinning, and \(v\).
\end{theorem}

The fact that our guarantee holds uniformly over pinnings means that the algorithm can give joint samples as follows.
After sampling one spin, pin it to its sampled value and query the next vertex.
By the chain rule this samples the exact joint distribution on any specified \(m\) vertices in expected \(O(m)\) time, given a mutable pinning map with constant-time access.
In particular, sampling a full configuration takes expected time \(O(n)\) (see \Cref{cor:joint}).

Chen, Chen, Liu and Zhang~\cite[Thm.~1.4]{CCLZ26} asked whether subquadratic approximate counting is possible throughout the strict uniqueness region of the hard-core model.
Their reduction shows that a perfect marginal sampler with constant expected running time suffices for subquadratic counting at fixed relative accuracy.
They also suggest strong spatial mixing as a possible sufficient condition for efficient perfect marginal sampling~\cite[discussion after Rem.~1.5]{CCLZ26}.
Our \Cref{thm:main} supplies their sampling hypothesis for every fixed rational \(0<\lambda<\lc(\Delta)\), yielding the following corollary.

\begin{corollary}\label{cor:hc-count}
       Fix \(\Delta\ge3\) and rational \(0<\lambda<\lc(\Delta)\), and set \[ \theta=\frac14\left(1-\frac{\lambda}{\lc(\Delta)}\right), \qquad x=\frac{\log(1/(1-\theta))}{\log(\Delta/(1-\theta))}\in(0,1).
       \]
       On \(n\)-vertex graphs of maximum degree at most \(\Delta\), the hard-core
       partition function admits a fully polynomial-time randomized
       approximation scheme (FPRAS) with expected running time
       \[
              \widetilde O_{\Delta,\lambda}
              \bigl(n^{2-x}\varepsilon^{-2(1-x)}\bigr),
       \]
       where \(0<\varepsilon\le1\) is the relative error parameter.
\end{corollary}
\begin{proof}
       Apply Theorem~1.4 of Chen, Chen, Liu and Zhang~\cite{CCLZ26} with gap parameter \(\theta\) and the sampler of \Cref{thm:main}.
       Set their error parameter to \(\varepsilon'=\log(1+\varepsilon)\).
       Their multiplicative guarantee \(e^{\pm\varepsilon'}\) then gives relative error at most \(\varepsilon\), and \(\varepsilon'=\Theta(\varepsilon)\) for \(0<\varepsilon\le1\).
\end{proof}

\Cref{thm:main} and \cref{cor:hc-count} extend to antiferromagnetic two-spin systems with fixed rational parameters in the strict up-to-\(\Delta\) uniqueness region, using the same reduction of Chen, Chen, Liu and Zhang~\cite[Thm.~1.4]{CCLZ26}.
We give the details in a forthcoming subsection.

\subsection{Prior work and motivation}

Weitz~\cite{Wei06} showed why the uniqueness threshold \(\lc(\Delta)\) of the \(\Delta\)-regular tree governs approximation, even on bounded-degree graphs that may contain many short cycles.
His work shows that the marginal probability \(\mu_{G,\lambda}(v)\) is exactly the root marginal on a tree of self-avoiding walks starting at \(v\), with boundary conditions that account for walks closing a cycle~\cite[Thm.~3.1]{Wei06}.
There is a recursion for the root marginal in terms of \emph{messages} sent by its children, and each child sends a message that is a function of its own children.
For fugacities below \(\lc(\Delta)\), the influence of boundary spins at distance \(L\) on the root marginal decays exponentially in \(L\).
One can therefore truncate the tree at depth \(L\) and work back up from its leaves to obtain an approximation with additive error exponentially small in \(L\).
Repeating this calculation after successively conditioning vertices gives Weitz's deterministic approximation scheme for \(Z_G(\lambda)\).

The family of algorithms we study originates in Anand and Jerrum's \emph{lazy depth-first sampling}, which draws exact samples on a finite set of vertices even when the underlying graph is infinite~\cite{AJ21,AJ24}.
Their nearest-neighbor sampler for the hard-core model~\cite[Sec.~3.1]{AJ21} starts with the following observation.
Whatever the spins of the neighbors of a free vertex \(v\), its conditional probability of being vacant is at least \(1/(1+\lambda)\).
A sampler can therefore declare \(v\) vacant with that probability before inspecting any neighbor spins.
Chen, Chen, Liu and Zhang~\cite{CCLZ26} call this a \emph{zone of obliviousness}.
With the remaining probability the sampler enters what Anand and Jerrum call the \emph{zone of indecision}.
It queries the neighbors recursively in order, conditioning each query on the spins already drawn, until it finds an occupied neighbor or exhausts the list.
The resulting tree of recursive calls is bounded by a branching process with mean offspring \(\Delta\lambda/(1+\lambda)\).
When this bound is less than one, the tree has bounded expected size.
This proves constant expected running time for \(\lambda<1/(\Delta-1)\), the range given by the \emph{Dobrushin uniqueness criterion} for the hard-core model~\cite[Sec.~5.3]{Wei05}.
Our main interest is in relaxing this restriction to the strict tree uniqueness region \(\lambda<\lc(\Delta)\).

Anand and Jerrum's general sampler makes recursive calls on the sphere of radius \(L\) about \(v\) only when the choice of boundary spins could affect the answer~\cite[Alg.~1]{AJ21}.
Exponential strong spatial mixing makes the probability of this event exponentially small in \(L\), uniformly over spins already pinned.
On graph classes with uniformly subexponential neighborhood growth this gives constant expected time per queried vertex throughout the strict tree uniqueness region of the hard-core model~\cite[Cor.~5.2 and Sec.~6.1]{AJ21}.
On the \(\Delta\)-regular tree, however, there are \(\Delta(\Delta-1)^{L-1}\) vertices at distance \(L\) from the root.
To bound the expected number of calls by this argument, the probability of inspecting the sphere must decay fast enough to offset its size.
Feng, Guo and Yin use a related comparison of decay and growth to sample a full configuration in expected \(O(n)\) time for up-to-\(\Delta\) unique antiferromagnetic two-spin systems on graphs of subexponential neighborhood growth~\cite[Thm.~2.13]{FGY22}.

On \(\mathbb Z^2\), Anand and Jerrum adapted the sampler so that its recursive queries lie on the boundaries of squares in a fixed mesh~\cite[Alg.~1]{AJ24}.
This controls where previously sampled spins can lie, allowing them to adapt a spatial mixing estimate of Martinelli, Olivieri and Schonmann~\cite[Prop.~2.1]{MOS94} to bound the probability of querying a square's boundary.
For a \(q\)-spin system with a spin compatible with every spin, exponential \emph{set weak spatial mixing} then suffices to sample any finite set \(S\subset\mathbb Z^2\) exactly in expected \(O(|S|)\) time~\cite[Thm.~1.1 and Def.~2.1]{AJ24}.
Their mixing condition bounds the change in the joint law on a set by summing exponentially decaying influences over pairs of sites, one in the set and one on the boundary.
Liu, Wang and Yin give exact local samplers for Ising models with arbitrary external fields and edge activity \(1-1/(2\Delta)<\beta<(1-1/(2\Delta))^{-1}\), and for uniform proper \(q\)-colorings when \(q\ge65\Delta\)~\cite{LWY26}.

The cost of sampling one spin exactly also matters for approximate counting.
Here, the goal is a \emph{fully polynomial-time randomized approximation scheme} (FPRAS) for \(Z_G(\lambda)\).
This is a randomized algorithm that, for any \(\varepsilon>0\), returns an estimate \(\hat Z\) of \(Z_G(\lambda)\) such that \(\PP(|\hat Z-Z_G(\lambda)|\le\varepsilon Z_G(\lambda))\ge3/4\), and whose expected running time is polynomial in \(n\) and \(1/\varepsilon\).
An important question is whether the dependence on \(n\) can be made subquadratic on bounded-degree graphs.
The standard reduction estimates \(n\) conditional marginals using \(\widetilde O(n/\varepsilon^2)\) spin samples apiece, giving a time bound of \(\widetilde O(n^2/\varepsilon^2)\) even when each sample costs constant time~\cite[Lem.~2.5]{CCLZ26}.
For \(0<\varepsilon\le1\), Weitz's deterministic scheme takes \(O((n/\varepsilon)^{1+\log(\Delta-1)/\alpha})\) time when boundary influence decays as \(O(e^{-\alpha L})\) at distance \(L\)~\cite[Thm.~2.7]{Wei06}.
Anand, Feng, Freifeld, Guo and Wang~\cite{AFF+25} obtained subquadratic running times for \(\lambda=O(\Delta^{-3/2-\eta})\) with fixed \(\eta>0\) by using a random boundary condition to estimate a marginal.
If the boundary spins are drawn from their joint distribution, the root occupation probability conditional on those spins is an unbiased estimate of its marginal.
Spatial mixing can make its variance much smaller than that of a single root spin.
The reduction of Chen, Chen, Liu and Zhang~\cite{CCLZ26} relies on a variance bound strong enough to give subquadratic counting throughout strict uniqueness whenever each successive boundary spin can be sampled exactly in constant expected time.

Our recursive marginal sampler is based on sampling a random term of a Taylor expansion of the message update function, and multiplying independent recursive samples for each factor in the monomial.
This idea has been used in several contexts, including the study of unbiased Monte Carlo methods for nonlinear problems and Bernoulli factories.
Bakhtin and Mueller~\cite{BM10} use a similar recursion for the semilinear wave equation, drawing a power-series term and evaluating its monomial by multiplying independent recursive estimates.
Blanchet, Chen and Glynn~\cite[Sec.~2]{BCG15} and Dauchet et al.~\cite{DBB+18} sample a Taylor term and multiply independent samples centered at the expansion point to estimate a nonlinear function of an expectation without bias.
For exact coin simulation (an application of Bernoulli factories), Nacu and Peres~\cite[Prop.~16]{NP05} draw a random degree and multiply independent coin outcomes, and Koskela, Łatuszyński and Spanò~\cite{KLS24} propagate coin outcomes up a branching tree.
He, Wang and Yin~\cite[Sec.~III]{HWY22} adapt Anand and Jerrum's recursion to constraint satisfaction problems in the Lovász local lemma regime.
They sample directly from a uniform component of a variable's marginal and use recursive queries and a Bernoulli factory to sample from the remaining component.
The induction on states we use to prove the sampler is unbiased is an instance of Huber's local correctness principle~\cite{Hub19}.

\subsection{Extension to antiferromagnetic two-spin systems}

The hard-core model forbids an edge from having spin \(1\) at both ends.
More generally, consider a model which gives an edge weight \(\beta\) if both spins are \(1\), weight \(\gamma\) if both are \(0\), and weight one if they differ.
For a configuration \(\sigma\in\{0,1\}^V\), let \(n_1(\sigma)\) count the number of vertices of spin \(1\), and let \(m_i(\sigma)\) count the number of edges with both endpoints of spin \(i\).
The Gibbs distribution \(\mu_{G,\beta,\gamma,\lambda}\) gives \(\sigma\) probability proportional to \[ w_G(\sigma)=\lambda^{n_1(\sigma)}\beta^{m_1(\sigma)}\gamma^{m_0(\sigma)}.
\]
We consider the well-studied \emph{antiferromagnetic} regime defined by the conditions \(\beta\gamma<1\), with \(0\le\beta\le\gamma\) and \(\gamma,\lambda>0\).
Taking \((\beta,\gamma)=(0,1)\) recovers the hard-core model, and taking \(0<\beta=\gamma<1\) gives the antiferromagnetic Ising model.
For a pinning \(\tau\) of positive probability, \(\mu^\tau_{G,\beta,\gamma,\lambda}(v)\) denotes the conditional probability that \(v\) has spin \(1\).

\subsubsection{Tree recursions}
Consider a finite rooted tree with a feasible pinning.
For a vertex \(v\), let \(Z_v^j\) be the total weight in the subtree rooted at \(v\) with spin \(j\) at \(v\), using only the edges and pinned vertices in that subtree.
If \(p_v\) is the probability that \(v\) has spin \(1\) in this subtree, the message \(v\) sends its parent is the \emph{marginal ratio} \(r_v=Z_v^1/Z_v^0=p_v/(1-p_v)\), with \(r_v=\infty\) when \(p_v=1\).
At a free root, the probability of spin \(1\) is \(r_v/(1+r_v)\).
To compute the message of a free vertex \(v\), fix its spin.
Each child \(u\) contributes \(\beta Z_u^1+Z_u^0\) if \(v\) has spin \(1\), and \(Z_u^1+\gamma Z_u^0\) if \(v\) has spin \(0\).
The child subtrees are independent given the spin of \(v\), so their contributions multiply.
For children \(u_1,\ldots,u_k\) this gives the recursion of Li, Lu and Yin~\cite[Eq.~(1)]{LLY13},
\begin{equation}\label{eq:tree-ratio}
       r_v=T_k(r_{u_1},\ldots,r_{u_k}),\qquad T_k(\boldsymbol r)=\lambda\prod_{i=1}^k h_0(r_i),\qquad h_0(r)=\frac{\beta r+1}{r+\gamma}.
\end{equation}
A free leaf sends \(T_0=\lambda\).
A child pinned to \(1\) sends \(\infty\) and contributes \(h_0(\infty)=\beta\), while a child pinned to \(0\) sends \(0\) and contributes \(h_0(0)=1/\gamma\).
Thus, at a vertex with \(k\) free children, \(a\) children pinned to \(1\) and \(b\) children pinned to \(0\), we write the same update as
\begin{equation}\label{eq:tree-pinned}
       T_{k,a,b}(\boldsymbol r) =T_{k+a+b}(\boldsymbol r,\underbrace{\infty,\ldots,\infty}_{a}, \underbrace{0,\ldots,0}_{b}) =\beta^a\gamma^{-b}T_k(\boldsymbol r).
\end{equation}
Here an empty product is one, including when \(\beta=0\) and \(a=0\).

Following Li, Lu and Yin~\cite{LLY13}, we work in the potential coordinate \(y=\Phi(r)\).
The derivative of \(\Phi\) is the weight Li, Lu and Yin use to measure errors in the marginal ratios~\cite[App.~C]{LLY13},
\begin{equation}\label{eq:general-potential}
       \Phi'(r)=\frac{1}{\sqrt{r(\beta r+1)(r+\gamma)}}\qquad (r>0).
\end{equation}
We take \(\Phi(1)=0\) for \(\beta>0\) and \(\Phi(r)=2\arsinh\sqrt{r/\gamma}\) for \(\beta=0\).
Set \(y_v=\Phi(r_v)\) at each free vertex.
If \(u_1,\ldots,u_k\) are its free children, the parent message is
\begin{equation}\label{eq:tree-potential}
       y_v=\FF_{k,a,b}(y_{u_1},\ldots,y_{u_k}),\qquad
       \FF_{k,a,b}(\boldsymbol y)=\Phi\bigl(T_{k,a,b}(\Phi^{-1}(y_1),\ldots,\Phi^{-1}(y_k))\bigr).
\end{equation}
For the hard-core model \((\beta,\gamma)=(0,1)\), the ratio update is Weitz's tree recursion~\cite[Sec.~3]{Wei06}.
We use the simpler normalization \(y=\Phi(r)/2=\arsinh\sqrt r\) in the hard-core proof.
Since \(1+r=\cosh^2 y\), the ratio and potential updates for \(k\) free children are
\begin{align}\label{eq:tree-hard-core}
       T_k(\boldsymbol r) & =\lambda\prod_{i=1}^k(1+r_i)^{-1}, & F_k(\boldsymbol y) & =\arsinh\!
       \left(\sqrt\lambda\prod_{i=1}^k\sech y_i\right).
\end{align}

To state the uniqueness condition, consider the infinite \((m+1)\)-regular tree.
Each nonroot vertex has \(m\) children.
When they all send the same marginal ratio \(r\), the general update~\eqref{eq:tree-ratio} reduces to the scalar recursion~\cite[Sec.~2.2]{LLY13}
\begin{equation}\label{eq:tree-diagonal}
       f_m(r)=T_m(r,\ldots,r)=\lambda h_0(r)^m.
\end{equation}
For \(m\ge1\), \(f_m\) is strictly decreasing and has a unique positive fixed point \(\widehat r_m\).
The magnitude \(|f_m'(\widehat r_m)|\) measures how a common perturbation of the child marginal ratios propagates one level toward the root.
For asymmetric interactions this magnitude can exceed one on a tree of smaller degree even when it is strictly less than one on the \(\Delta\)-regular tree~\cite[Sec.~5]{LLY13}.
Li, Lu and Yin therefore require strict contraction at the fixed point for every \(1\le m<\Delta\)~\cite[Def.~7]{LLY13}.
We use the quantitative formulation of Chen, Chen, Liu and Zhang~\cite[Def.~2.1]{CCLZ26}.

\begin{definition}\label{def:uniqueness}
       The parameters are \emph{up-to-\(\Delta\) unique with gap \(\delta\)}, where \(0<\delta<1\), if for every \(1\le m<\Delta\), \[ |f_m'(\widehat r_m)| =\frac{m(1-\beta\gamma)\widehat r_m} {(\beta\widehat r_m+1)(\widehat r_m+\gamma)} \le 1-\delta.
       \]
\end{definition}

\Cref{def:uniqueness} tests a common perturbation at a single fixed point for each degree.
What makes it useful for sampling is that it also controls unequal child messages, far from the fixed point.
In the coordinate \(\Phi\), the theorem of Chen, Liu and Vigoda~\cite[Thm.~6.2]{CLV23} implies that the sum of the absolute partial derivatives of \(\FF_{m,0,0}\) is at most \(\sqrt{1-\delta}\) for every \(1\le m<\Delta\) (see \Cref{sec:pinned-contraction} for the gap convention).
In our main result for general antiferromagnetic two-spin systems stated below, we use that sum to bound how often the sampler must consult its children to account for the linear part of a message correction.

\begin{theorem}\label{thm:two-spin}
       Fix \(\Delta\ge3\) and rational antiferromagnetic parameters \((\beta,\gamma,\lambda)\) that are up-to-\(\Delta\) unique with gap \(\delta>0\).
       On any finite graph \(G\) of maximum degree at most \(\Delta\), given a feasible pinning \(\tau\) and a vertex \(v\), there is a randomized algorithm that returns one with probability \(\mu^\tau_{G,\beta,\gamma,\lambda}(v)\) and zero otherwise.
       Its expected running time and expected number of local adjacency and pinning queries are \(O_{\Delta,\beta,\gamma,\lambda,\delta}(1)\), uniformly in \(G,\tau,v\).
\end{theorem}

As in the case of the hard-core model, this was the only missing ingredient in the reduction of Chen, Chen, Liu and Zhang~\cite[Thm.~1.4]{CCLZ26} to subquadratic approximate counting.
We therefore immediately obtain the following corollary.

\begin{corollary}\label{cor:two-count}
       Under the assumptions of \Cref{thm:two-spin}, set \[ x=\frac{\log(1/(1-\delta))}{\log(\Delta/(1-\delta))}\in(0,1).
       \]
       On \(n\)-vertex graphs of maximum degree at most \(\Delta\), the partition function \(\sum_\sigma w_G(\sigma)\) has an FPRAS with expected running time
       \[
              \widetilde O_{\Delta,\beta,\gamma,\lambda,\delta}
              \bigl(n^{2-x}\varepsilon^{-2(1-x)}\bigr)
       \]
       for relative-error parameter \(0<\varepsilon\le1\).
\end{corollary}
\begin{proof}
       The sampler of \Cref{thm:two-spin} satisfies the hypothesis of the two-spin reduction of Chen, Chen, Liu and Zhang~\cite[Thm.~1.4]{CCLZ26} for the gap \(\delta\) in \Cref{def:uniqueness}.
       Use the same accuracy parameter as in the proof of \Cref{cor:hc-count}.
\end{proof}

\subsection{High-level summary}

The core of our recursive marginal sampler is the following random sign sampling procedure based on a Taylor expansion.
Suppose that for some function \(g(\boldsymbol z)\) where \(\boldsymbol z=(z_1,\dotsc,z_k)\) we want to sample a random sign \(X\in\{-1,1\}\) of mean \(g(\boldsymbol e)\) for some input \(\boldsymbol e\) to \(g\) which is close to zero.
As a motivating example, suppose that for some integer \(k\ge 1\) we define \(g\) and its Taylor expansion about zero as follows: \[ g(\boldsymbol z) = \frac{2k}{3k - \sum_{i=1}^kz_i}=\sum_\alpha a_\alpha \boldsymbol z^\alpha, \] where we use standard monomial notation \(\boldsymbol z^\alpha=\prod_{i=1}^k z_i^{\alpha_i}\) for \(\alpha\in\mathbb Z_{\ge0}^k\).
By our very special choice of \(g\), we have that \(a_\alpha\ge 0\) with \(\sum_{\alpha}a_\alpha = 1\), so that in a random experiment we can draw the term indexed by \(\alpha\) with probability \(a_\alpha\) and then return the product of independent signs of mean \(e_i\) for each \(i\) with multiplicity \(\alpha_i\).
Then the mean of the returned sign is \(\sum_\alpha a_\alpha \boldsymbol e^\alpha = g(\boldsymbol e)\) as desired.
In practice, the coefficients \(a_\alpha\) may be negative, larger than one, or fail to sum to one.
We must use a more careful construction and conditions on \(g\) which ensure that nonetheless, this idea can be implemented.
The main technical work is to show that for the functions of interest and their Taylor expansions, we can find a suitable set of probabilities \(b_\alpha\) with \(|a_\alpha|\le b_\alpha\) and \(\sum_\alpha b_\alpha\le 1\).
Handling negative coefficients turns out to be easy, and if \(\sum_\alpha b_\alpha< 1\) then with any remaining probability we can return a fair sign so that the overall mean is preserved.

In our algorithm, the independent signs of mean \(e_i\) are obtained by recursively calling the same procedure on the children of a vertex in a tree of recursive calls.
Thus, the constant term and any remaining probability \(1-\sum_{\alpha}b_\alpha\) correspond to a \emph{zone of obliviousness} in which the sampler can return without consulting any children, while the other terms correspond to a \emph{zone of indecision} in which the sampler must recursively consult some children.
A selected monomial of degree \(|\alpha|=\sum_i\alpha_i\) requires \(|\alpha|\) child calls, counting repeated calls to the same child, so the expected number of child calls is \(\sum_\alpha |\alpha|b_\alpha\).
We now describe this construction for the hard-core model.
The extension to antiferromagnetic two-spin systems is straightforward.

Suppose that we are working in message coordinates and thus we wish to know the message \(y\) of a vertex \(v\) in a finite graph \(G\) with maximum degree \(\Delta\), given a feasible pinning \(\tau\).
We determine \(y\) recursively from the messages of its children, which are determined by the messages of their children, and so on, but instead of recursively sampling the messages themselves, we start from a fixed local approximation \(\hat y\) of the message \(y\) and recursively sample a sign in order to compute a correction to it.

Call a vertex \emph{unforced} if it is unpinned and has no neighbor pinned to spin \(1\).
Write \(H\) for the subgraph of \(G\) induced by the unforced vertices.
The sampler accesses \(H\) implicitly.
To decide whether an encountered vertex \(w\) belongs to \(H\), it checks the pinning status of \(w\) and, if \(w\) is unpinned, of its neighbors in \(G\).
This takes at most one adjacency-list query and \(\Delta+1\) pinning queries.
A \emph{state} \(s=(S,v)\) represents the graph \(H-S\) rooted at \(v\), where \(S\) is the set of vertices excluded from this call.
The root call starts with \(S=\varnothing\).
Read the neighbors of \(v\) in \(G\) in a fixed order and retain the unforced vertices outside \(S\), giving the list \(u_1,\ldots,u_k\).
The call at \(u_i\) inherits its parent's set \(S\) and adds the parent vertex \(v\) and the first \(i-1\) neighbors in this list.
Its state is therefore \(s_i=(S\cup\{v,u_1,\ldots,u_{i-1}\},u_i)\).
In the hard-core potential coordinate of \eqref{eq:tree-hard-core}, the message of state \(s\) is \(y_s=F_k(y_{s_1},\ldots,y_{s_k})\), where \(y_{s_i}\) is the message of the child state \(s_i\).
At a nonroot leaf \(s=(S,v')\), the vertex \(v'\) has no neighbors in \(H-S\), so we know its message \(y_s=\arsinh\sqrt\lambda\) exactly.
Its correction is therefore a fair sign of mean zero.

The recursive step proceeds as follows.
Since the root is handled differently to produce an actual marginal sample instead of a message in potential coordinates, we focus on recursion at a nonroot state.
For a small, global parameter \(0<\rho<1\) fixed in advance, truncating Weitz's deterministic self-avoiding-walk tree recursion~\cite[Sec.~5]{Wei06} at a suitable depth \(L=O(1)\) gives a \emph{local message approximation} \(\hat y_s\) satisfying \(|y_s-\hat y_s|\le\rho^2\) (\Cref{sec:hc-analytic}).
The truncation uses a constant number of oracle queries.
At recursion depth \(\ell\), the stack scans for membership in the deletion set take \(O(\ell+1)\) time in total (\Cref{sec:hc-local}).
We seek a sign \(X_s\in\{-1,1\}\) with mean \(e_s=(y_s-\hat y_s)/\rho\in[-\rho,\rho]\).
Then \(\hat y_s+\rho X_s\) is an unbiased estimator of \(y_s\).
We refer to the mean \(e_s\) as the \emph{scaled error} of the local message approximation \(\hat y_s\).
Write \(\hat{\boldsymbol y}=(\hat y_{s_i})_{i=1}^k\) and \(\boldsymbol e=(e_{s_i})_{i=1}^k\) for the local message approximations at the children and their scaled errors.
Since the exact child messages are \(\hat{\boldsymbol y}+\rho\boldsymbol e\), the scaled error at a nonroot state satisfies \(e_s=g_s(\boldsymbol e)\), where \(g_s\) and its Taylor expansion about zero are \[ g_s(\boldsymbol z)=\frac{F_k(\hat{\boldsymbol y}+\rho\boldsymbol z)-\hat y_s}{\rho} =\sum_{\alpha}a_{s,\alpha}\boldsymbol z^\alpha.
\]

As in the motivating example for the core of the recursion, we want the \emph{mean} of a random sign \(X_s\) to equal the sum of the Taylor series evaluated at \(\boldsymbol e\), which is \(g_s(\boldsymbol e)\) itself.
Suppose that each term \(\alpha\) has a rational selection probability \(b_{s,\alpha}\ge |a_{s,\alpha}|\), with \(\sum_\alpha b_{s,\alpha}\le1\) as shown to be possible in \Cref{sec:implementation}.
Now select the term indexed by \(\alpha\) with probability \(b_{s,\alpha}\), and when we select a given index \(\alpha\), recursively compute its child signs and multiply their product by an independent sign of mean \(a_{s,\alpha}/b_{s,\alpha}\).
With the unused probability, return a fair sign.
Averaging over this experiment recovers the full correction, because by construction we have \[ \E X_s=\sum_{\alpha:\,b_{s,\alpha}>0} b_{s,\alpha}\frac{a_{s,\alpha}}{b_{s,\alpha}}\boldsymbol e^\alpha =g_s(\boldsymbol e)=e_s.
\]

At the root state \(s_\star\), let \(p=\mu^\tau_{G,\lambda}(v)\) be the occupation probability.
We choose the decoder function \(D_k\) as in \eqref{eq:decoder} so that \(D_k(\boldsymbol y)=2p-1\) at the exact child messages.
A sign \(X_{s_\star}\) with this mean satisfies \(\PP(X_{s_\star}=+1)=p\), so we return occupied exactly when \(X_{s_\star}=+1\).

To draw this sign, apply the same Taylor sampling rule to \(g_{s_\star}(\boldsymbol z)=D_k(\hat{\boldsymbol y}+\rho\boldsymbol z)\).
The local message approximations give the estimate \(\hat p=(1+D_k(\hat{\boldsymbol y}))/2\) of \(p\).
The constant term contributes \(2\hat p-1\) to the mean without a recursive call.
The nonconstant terms use the child signs and together contribute \(2(p-\hat p)\).
\Cref{sec:implementation} shows how to select a Taylor term at both root and nonroot states without listing the coefficients and explains why the probabilities \(b_{s,\alpha}\) exist for any recursion step we can encounter in the strict uniqueness region of the hard-core model.
We give the procedure as \Cref{alg:spin} below.

\begin{algorithm}[htbp]
       \DontPrintSemicolon
       \SetAlgoCaptionSeparator{.}
       \SetKwProg{Proc}{Procedure}{}{}
       \KwIn{Local oracles for \(G,\tau\), a vertex \(v\), and fixed \(\Delta,\lambda\) as in \Cref{thm:main}.}
       \KwOut{A bit equal to \(1\) with probability \(\mu^\tau_{G,\lambda}(v)\).}
       \lIf{\(v\) is pinned}{\KwRet \(\tau(v)\)}
       \lIf{\(v\) has an occupied pinned neighbor}{\KwRet \(0\)}
       Set \(s_\star\gets(\varnothing,v)\), with an empty set of deletions at the root\; \KwRet \(\mathbf{1}\{\mathsf{Sign}(s_\star)=+1\}\)\; \BlankLine \Proc{\(\mathsf{Sign}(s)\)}{ Write \(s=(S,u)\) and read the adjacency list of \(u\) in \(G\) in its fixed order\; For each listed \(w\) outside \(S\), query its pinning status.
              If it is unpinned, read \(N_G(w)\) and retain \(w\) exactly when none of those neighbors is pinned to \(1\)\; Denote the retained neighbors in order by \(u_1,\ldots,u_k\)\; For each \(i\), set \(S_i\gets S\cup\{u,u_1,\ldots,u_{i-1}\}\) and \(s_i\gets(S_i,u_i)\)\; \lIf{\(s\ne s_\star\) and \(k=0\)}{\KwRet a fair sign} Compute the local message approximations \(\hat{\boldsymbol y}\) at the children to depth \(L\)\; \lIf{\(s=s_\star\)}{use \(g_s(\boldsymbol z)=D_k(\hat{\boldsymbol y}+\rho\boldsymbol z)\)} \lElse{compute \(\hat y_s\) to depth \(L\) and use \(g_s(\boldsymbol z)=(F_k(\hat{\boldsymbol y}+\rho\boldsymbol z)-\hat y_s)/\rho\)} Draw one index \(\alpha\) using the masses \(b_{s,\alpha}\) for \(g_s\), assigning the remaining mass to \(\bot\)\; \lIf{\(\alpha=\bot\)}{\KwRet a fair sign} Draw \(X\in\{-1,1\}\) with \(\PP(X=1)=(1+a_{s,\alpha}/b_{s,\alpha})/2\)\; \ForEach{\(i\) with \(\alpha_i>0\)}{ Repeat \(\alpha_i\) times, each time setting \(X\gets X\cdot\mathsf{Sign}(s_i)\) with fresh random bits\; } \KwRet \(X\)\; } \caption{Perfect hard-core marginal sampler \(\Spin(G,\lambda,\tau,v)\).
       }\label{alg:spin}
\end{algorithm}

To see why \Cref{alg:spin} is unbiased, induct on the number of vertices in \(H-S\).
At a nonroot leaf \(\hat y_s=y_s\), so the fair sign has the required mean \(e_s=0\).
Each child graph has fewer vertices, hence its sign has mean \(e_{s_i}\) by induction.
The averaging identity above now gives mean \(e_s\) at each nonroot state and \(2p-1\) at the root.
Hence the probability of returning spin \(1\) is \(\PP(X_{s_\star}=+1)=p\).

For the hard-core model, strict up-to-\(\Delta\) uniqueness is equivalent to \(\lambda<\lc(\Delta)\).
Every nonroot state has \(k<\Delta\) children because its parent vertex has been deleted.
The hard-core normalization gives \(F_k(\boldsymbol y)=\FF_{k,0,0}(2\boldsymbol y)/2\), so the factors of two cancel when taking a partial derivative.
Thus the potential contraction bound~\eqref{eq:LLY-bound} of Chen, Liu and Vigoda~\cite[Thm.~6.2]{CLV23} gives \(\sum_i|\partial_i F_k(\hat{\boldsymbol y})|\le q<1\) at every such state, uniformly over the child approximations.

At a nonroot state, the input scaling by \(\rho\) in \(g_s\) cancels the division by \(\rho\) at first order, so the coefficient of \(z_i\) is exactly \(\partial_i F_k(\hat{\boldsymbol y})\).
Rounding these absolute coefficients up to rational selection probabilities adds at most \(\rho\) to their sum.
A term of degree \(j\ge2\) involves \(j\) recursive calls, but its coefficient carries a factor \(\rho^{j-1}\).
By Cauchy's estimate, we can choose the selection probabilities so that, even counting all \(j\) child calls required by a term of degree \(j\), terms of degree two and higher contribute only \(O(\rho)\) expected calls per nonroot state.
The constant term requires no child calls.
Choosing \(\rho\) sufficiently small therefore bounds the expected number of child calls by \(q+O(\rho)\le\kappa<1\), uniformly over nonroot states.
Starting from one such call, the expected number of calls \(\ell\) generations later is at most \(\kappa^\ell\).
The root is called only once, so its decoder needs only a uniform bound on the expected degree of its chosen term, even when it has \(\Delta\) children.
This gives constant expected total work, including the cost of tracking deleted vertices along each branch (\Cref{lem:transfer}).

\subsection{Organization}

In \Cref{sec:principle} we give the sampling rule for an analytic recursion, and in \Cref{sec:hc-recursion} we implement it for the hard-core model using only local queries.
In \Cref{sec:two-spin} we prove \Cref{thm:two-spin}, giving the extension of the approach to antiferromagnetic two-spin systems.
In \Cref{sec:implementation} we describe how to choose a term of the Taylor series and sample its coefficient using fair bits.
In \Cref{app:hc-coeff,app:effectivity} we give the required arithmetic bounds for each model.

\section{From analytic contraction to perfect sampling}
\label{sec:principle}

The construction applies to analytic recursions for computing messages as numbers in \(\mathbb{R}\).
We represent a real number \(z\in[-1,1]\) by a random sign \(X\in\{-1,1\}\) with \(\E X=z\).
This means that \(\PP(X=+1)=(1+z)/2\).
Each state of the recursion is assumed to have a nonnegative integer rank, and each recursive call (child) must be at a state with strictly smaller rank.
In our applications the rank is the number of free vertices.

At the root state \(s\) the decoder \(D\) combines the child messages into \(D(\boldsymbol y)=2p_s-1\), where \(p_s\) is the conditional probability of spin \(1\) at the queried vertex.
A random sign \(X\in\{-1,1\}\) of this mean yields an exact marginal sample by returning \((1+X)/2\).
The following lemma constructs such a sign for a general real message recursion.

\begin{lemma}\label{lem:transfer}
       Suppose the root has at most \(\Delta\) children and a decoder \(D\).
       Each nonroot state \(s\) has a message \(y_s\) in a fixed compact real interval \(K\).
       If \(s\) is nonterminal, it has \(k\le\Delta-1\) children and its message satisfies \[ y_s=F_s(y_{s_1},\ldots,y_{s_k}).
       \]
       Assume the following.
       \begin{enumerate}[ref=(\roman*)]
              \item\label{hyp:contraction}
                    The maps \(F_s\) belong to a finite family, and for a fixed rational \(q<1\) with \(q\ge0\), \[ \sup_{K^k}\|\nabla F_s\|_1\le q.
                    \]
              \item\label{hyp:approximation}
                    For any fixed accuracy \(\epsilon>0\), one can compute a local message approximation \(\hat y_s\in K\) at each nonroot state such that \(|y_s-\hat y_s|\le\epsilon\).
                    At a terminal nonroot state the message is known and \(\hat y_s=y_s\).
              \item\label{hyp:analyticity}
                    There are fixed rational \(h,M_F,M_D>0\), with \(M_F,M_D\ge1\), such that every \(F_s\) is holomorphic on a neighborhood of the closed radius-\(h\) polydisc about every point of \(K^k\) and has modulus at most \(M_F\) there.
                    The decoder \(D\) has the same property with modulus bound \(M_D\).
                    The maps \(F_s\) and \(D\) take real values on a real neighborhood of their respective message domains.
              \item\label{hyp:decoder-margin}
                    For a fixed rational \(0<\zeta\le1/2\), the root decoder satisfies \(|D(\hat{\boldsymbol y})|\le1-2\zeta\) for every admissible vector \(\hat{\boldsymbol y}\) of local message approximations at the children.
              \item\label{hyp:evaluation}
                    Write \(\hat{\boldsymbol y}\) for the vector of local message approximations at the children.
                    Consider the Taylor expansion in \(\boldsymbol w\) about zero of \(F_s(\hat{\boldsymbol y}+\boldsymbol w)-\hat y_s\) at a nonterminal nonroot state, or of \(D(\hat{\boldsymbol y}+\boldsymbol w)\) at the root.
                    Each coefficient of degree \(j\) has a certified evaluation to error \(2^{-t}\) in time polynomial in \(j+t\), including the constant terms \(F_s(\hat{\boldsymbol y})-\hat y_s\) and \(D(\hat{\boldsymbol y})\), respectively.
                    At recursion depth \(\ell\), local access and the computation of \(\hat y_s\) take time polynomial in \(\ell\), with uniform degree and constants.
       \end{enumerate}
       Then a sign of mean \(D(\boldsymbol y)\) can be sampled exactly with constant expected total work, uniformly over root queries satisfying these hypotheses with the same bounds.
\end{lemma}

\begin{proof}
       Choose a positive rational \(\rho<\min\{1,h\}\), to be fixed sufficiently small, and apply assumption~\ref{hyp:approximation} with accuracy \(\epsilon=\rho^2\) to compute \(\hat y_s\).
       Define the scaled error \[ e_s=\frac{y_s-\hat y_s}{\rho}, \] noting that \(|e_s|\le \rho<1\).
       At each nonroot state \(s\), our goal is to sample a sign \(X_s\in\{-1,1\}\) with mean \(e_s\).
       Such a sign gives an unbiased estimate \(\hat y_s+\rho X_s\) of the exact message \(y_s\).
       For a nonterminal nonroot state, write \(\hat{\boldsymbol y}=(\hat y_{s_i})_{i=1}^k\).
       For a multi-index \(\alpha\in\mathbb Z_{\ge0}^k\), let \(|\alpha|=\sum_i\alpha_i\), \(\alpha!
       =\prod_i\alpha_i!\), and \(\boldsymbol z^\alpha=\prod_i z_i^{\alpha_i}\).
       Expand
       \begin{equation}\label{eq:res-series}
              g_s(\boldsymbol z)
              =\frac{F_s(\hat{\boldsymbol y}+\rho\boldsymbol z)-\hat y_s}{\rho}
              =\sum_{\alpha}a_{s,\alpha}\boldsymbol z^\alpha.
       \end{equation}
       Substituting \(y_{s_i}=\hat y_{s_i}+\rho e_{s_i}\) gives the exact recursion for the scaled error,
       \begin{equation}\label{eq:error-rec}
              e_s=g_s(e_{s_1},\ldots,e_{s_k}).
       \end{equation}
       The gradient bound in~\ref{hyp:contraction} makes \(F_s\) \(q\)-Lipschitz in the maximum norm.
       By~\ref{hyp:approximation}, the errors in the child messages therefore give \(|F_s(\hat{\boldsymbol y})-y_s|\le q\rho^2\), and the parent error satisfies \(|y_s-\hat y_s|\le\rho^2\).
       The triangle inequality now bounds the constant term of~\eqref{eq:res-series} after division by \(\rho\).
       Its linear coefficients are the partial derivatives at \(\hat{\boldsymbol y}\), so~\ref{hyp:contraction} gives the second bound below.
       \begin{align}\label{eq:three-bounds}
              |a_{s,0}| & \le(1+q)\rho\le2\rho,                             &
              \sum_i|a_{s,\mathbf e_i}|
                        & =\sum_i|\partial_iF_s(\hat{\boldsymbol y})|\le q.
       \end{align}
       Here \(\mathbf e_i\) denotes the \(i\)th coordinate multi-index and \(\partial_i\) denotes the partial derivative with respect to the \(i\)th coordinate.
       For \(j=|\alpha|\ge1\), Cauchy's estimate on the radius-\(h\) polydisc in~\ref{hyp:analyticity} gives \(|a_{s,\alpha}|\le M_F \rho^{j-1}h^{-j}\).
       There are at most \(k^j\)
       multi-indices of degree \(j\), so, for \(k\rho/h<1\),
       \begin{equation}\label{eq:tail-order}
              \sum_{|\alpha|\ge2}|\alpha|\,|a_{s,\alpha}|
              \le\frac{M_F}{\rho}\sum_{j\ge2}j(k\rho/h)^j=O(\rho).
       \end{equation}
       For \(k=0\), the tail is empty.
       All these bounds stated as \(O(\rho)\) are uniform in the state \(s\).

       To obtain rational selection probabilities \(b_{s,\alpha}\ge|a_{s,\alpha}|\), assign mass \(2\rho\) to the constant term, use the certified evaluations in~\ref{hyp:evaluation} to round the absolute values of the linear coefficients upward with total excess at most \(\rho\), and use a Cauchy majorant for the tail.
       \Cref{sec:implementation} gives the construction and a geometric sampler for the degree.
       Thus, for sufficiently small fixed \(\rho\),
       \begin{align}\label{eq:budget}
              \sum_\alpha b_{s,\alpha}        & \le q+O(\rho)\le\kappa, &
              \sum_\alpha|\alpha|b_{s,\alpha} & \le q+O(\rho)\le\kappa, &
              \kappa                          & :=\frac{1+q}{2}<1.
       \end{align}

       For a series \(g(\boldsymbol z)=\sum_\alpha a_\alpha\boldsymbol z^\alpha\) with majorants \(b_\alpha\) of total mass at most one, select the multi-index \(\alpha\) with probability \(b_\alpha\).
       With probability \(1-\sum_\alpha b_\alpha\), select no term and return a fair sign.
       If \(\alpha\) is selected, draw a coefficient sign of mean \(a_\alpha/b_\alpha\) and, for each \(i\), draw \(\alpha_i\) input signs of mean \(z_i\).
       Draw all these signs independently, including repeated occurrences of one input, and return their product.
       The mean conditioned on selecting multi-index \(\alpha\) is \((a_\alpha/b_\alpha)\boldsymbol z^\alpha\), so the output mean is \(g(\boldsymbol z)\) as desired.
       The expected number of input signs needed is \(\sum_\alpha|\alpha|b_\alpha\).

       We now construct \(X_s\) at nonroot states by recursion and verify its mean by induction on the rank of the state.
       At a terminal state, assumption~\ref{hyp:approximation} gives \(e_s=0\), so we return a fair sign.
       Otherwise, apply the above series-based recursion to \(g_s\), whose Taylor coefficients are real by~\ref{hyp:analyticity}.
       For each factor of the selected monomial, make a fresh recursive call to the corresponding child.
       Each child has smaller rank, so by induction each call at \(s_i\) terminates almost surely and returns an independent sign of mean \(e_{s_i}\).
       The selected degree and the running time of the coefficient coin in \Cref{sec:implementation} are both finite almost surely, which gives termination at \(s\).
       The scaled error recursion~\eqref{eq:error-rec} now gives \[ \E[X_s]=g_s(e_{s_1},\ldots,e_{s_k})=e_s.
       \]

       For the root state, we want a sign of mean \(D(\boldsymbol y)\).
       To obtain this, expand \(D(\hat{\boldsymbol y}+\rho\boldsymbol z)\) in the same way.
       Assumption~\ref{hyp:decoder-margin} bounds the absolute value of the constant coefficient by \(1-2\zeta\).
       Applying Cauchy's estimate with the decoder bound \(M_D\) from~\ref{hyp:analyticity} gives total absolute mass \(O(\rho)\) for the nonconstant coefficients.
       Assign mass \(1-\zeta\) to the constant term and use rational Cauchy majorants for the remaining terms.
       On decreasing \(\rho\) further if necessary, their total mass is at most one.
       The selected degree has an exponential tail and hence finite mean.
       Using independent child signs of means \(e_{s_i}\), the signed-series procedure returns a sign of mean \(D(\boldsymbol y)\).
       This also covers a root with no children, whose decoder has only a constant term.

       \emph{Expected work.}
       At each nonroot call, conditional on the past, the expected number of recursive children is at most \(\kappa\) by \eqref{eq:budget}.
       Starting with one such call, let \(N_\ell\) count the calls in generation \(\ell\).
       Then
       \begin{equation}\label{eq:generation-bound}
              \E N_\ell\le\kappa^\ell,\qquad
              \E\sum_{\ell\ge0}
              N_\ell\le\frac1{1-\kappa}.
       \end{equation}
       With the certified evaluations in~\ref{hyp:evaluation}, the coefficient coin procedure of \Cref{sec:implementation} has expected cost polynomial in the selected degree.
       The degree has an exponential tail, so the expected arithmetic cost per call is uniformly bounded.
       Assumption~\ref{hyp:evaluation} also bounds the cost of local access and computing \(\hat y_s\) by a polynomial in \(\ell\).
       Consequently the expected total work is bounded by \(C\sum_{\ell\ge0}(\ell+1)^a\kappa^\ell<\infty\) for fixed \(C,a\).
       The root has finite expected work and offspring, and the same bound applies to the computation started by each child.
\end{proof}

The construction uses the derivative sum itself as the branching parameter.
Analyticity contributes only the \(O(\rho)\) nonlinear correction in \eqref{eq:tail-order}; it does not impose a second contraction condition.
The fixed choice of \(\rho\) may depend on the uniqueness gap, and no uniform bound as that gap vanishes is asserted.

\section{The hard-core model}\label{sec:hc-recursion}

\subsection{Exact recursion and potential contraction}

Let \(H\) denote the subgraph of \(G\) induced by the unpinned vertices with no occupied pinned neighbor.
Every independent set of \(H\) extends uniquely to one consistent with \(\tau\), by adjoining the occupied pins.
Their contribution to the weight is a common factor, so \(\mu^\tau_{G,\lambda}(v)=\mu_{H,\lambda}(v)\) for every \(v\in V(H)\).
\Cref{sec:hc-local} implements this reduction locally.

As in \Cref{alg:spin}, a state is a pair \(s=(S,u)\), where \(S\subseteq V(H)\) records the vertices deleted along the current branch and \(u\in V(H)\setminus S\) is the vertex queried in \(H-S\).
The root state for an unforced query vertex \(v\) is \(s_\star=(\varnothing,v)\).
Write \(r_s\) for the marginal ratio at \(u\) in \(H-S\) and \(y_s=\arsinh\sqrt{r_s}\) for its potential coordinate.
Throughout this section \(T_k\) denotes the ratio update~\eqref{eq:tree-ratio} with \((\beta,\gamma)=(0,1)\).
List the neighbors \(u_1,\ldots,u_k\) of \(u\) in \(H-S\) in the algorithm's fixed order.
The \(i\)th child call uses
\begin{equation}\label{eq:children}
       S_i=S\cup\{u,u_1,\ldots,u_{i-1}\},\qquad s_i=(S_i,u_i),\qquad 1\le i\le k.
\end{equation}
For these states the tree updates give
\begin{equation}\label{eq:recursion}
       r_s=T_k(r_{s_1},\ldots,r_{s_k}),\qquad y_s=F_k(y_{s_1},\ldots,y_{s_k}).
\end{equation}
Indeed, comparing the weights of independent sets in \(H-S\) with \(u\) occupied and vacant gives \[ r_s=\lambda\,\frac{Z_{H-(S\cup N_H[u])}(\lambda)}{Z_{H-(S\cup\{u\})}(\lambda)}.
\]
The quotient is the probability in \(H-(S\cup\{u\})\) that \(u_1,\ldots,u_k\) are all vacant.
Conditioning on \(u_1,\ldots,u_{i-1}\) being vacant leaves the graph \(H-S_i\), where \(u_i\) is vacant with probability \(1/(1+r_{s_i})\).
Multiplying these conditional probabilities gives the first identity by \eqref{eq:tree-hard-core}.
This is the ordered neighbor factorization in Weitz's proof of the self-avoiding-walk tree identity~\cite[Sec.~3]{Wei06}.
Applying the hard-core potential gives the second identity.
Since \(S_i\) also contains \(u\), each child graph \(H-S_i\) has fewer vertices than \(H-S\), and \(u_i\) has lost its neighbor \(u\).
Thus each nonroot state has at most \(d:=\Delta-1\) children.
We use contraction only at these nonroot states.

All messages lie in \(K=[0,A]\), where \(A=\arsinh\sqrt\lambda\).
Set
\begin{equation}\label{eq:eta}
       \xi=1-\frac{\lambda}{\lc(\Delta)},\qquad
       \eta=\frac{\xi}{2(1+\lambda)}\in(0,1/2).
\end{equation}
In particular, \(\eta\) is a positive rational number.

\begin{lemma}\label{lem:contraction}
       For \(0\le k\le d\), \[ \sup_{\boldsymbol y\in K^k} \sum_{i=1}^k|\partial_i F_k(\boldsymbol y)|\le1-\eta.
       \]
\end{lemma}
\begin{proof}
       Set \(m_i=\tanh^2y_i\) and \(B=\lambda\prod_i(1-m_i)\).
       Differentiating the potential map in \eqref{eq:tree-hard-core} gives \[ |\partial_iF_k|=\sqrt{\frac{B}{1+B}\,m_i}.
       \]
       For \(k\ge2\), let \(t_i=-\log(1-m_i)\) and
       \(x=1-\exp(-\sum_i t_i/k)\).
       Since \(t\mapsto\sqrt{1-e^{-t}}\) is concave on \([0,\infty)\), \[ \left(\sum_i|\partial_iF_k|\right)^2 \le \frac{k^2xB}{1+B},\qquad B=\lambda(1-x)^k.
       \]
       Elementary differentiation yields
       \[
              \max_{0\le x\le1}(k^2x-1)(1-x)^k
              =\frac{(k-1)^{k+1}}{k^k}
              =\frac1{\lc(k+1)}.
       \]
       The maximum occurs at \(x=1/k\).
       The thresholds \(\lc(k+1)\) decrease with \(k\ge2\) (differentiate \(k\log k-(k+1)\log(k-1)\), using \(\log(1+1/(k-1))<1/(k-1)\)).
       Thus \((k^2x-1)B\le\lambda/\lc(k+1)\le1-\xi\).
       It follows that \[ \frac{k^2xB}{1+B} \le1-\frac{\xi}{1+B} \le1-\frac{\xi}{1+\lambda}.
       \]
       For \(k=1\), the squared derivative is at most
       \(\lambda/(1+\lambda)\), which satisfies the same upper bound; for
       \(k=0\) there is nothing to prove.
       Finally use \(\sqrt{1-z}\le1-z/2\).
\end{proof}

This hard-core calculation gives the explicit contraction gap \(\eta\) in \eqref{eq:eta}.
For the general two-spin potential the corresponding bound is \eqref{eq:LLY-bound}.

\subsection{Local message approximations, analyticity, and the root decoder}
\label{sec:hc-analytic}

For a nonroot state, truncate the same ratio update at depth \(t\) by setting \[ Q_0(s)=0,\qquad Q_{t+1}(s)=T_k(Q_t(s_1),\ldots,Q_t(s_k)).
\]
These are rational computations on a bounded-depth recursion tree.
\Cref{lem:contraction} gives \[ \left|\arsinh\sqrt{Q_L(s)}-y_s\right|\le A(1-\eta)^L.
\]
For the fixed radius \(\rho\) of \Cref{lem:transfer}, choose \(L\ge1\)
so that \(A(1-\eta)^L\le \rho^2\), and set
\(\hat y_s=\arsinh\sqrt{Q_L(s)}\).
This choice can be made using the rational upper bound \(A\le1+\lambda\).
Each \(\hat y_s\) lies in \(K\).
At a leaf, \(Q_L(s)=\lambda\), so \(\hat y_s=y_s\).

At \(s_\star=(\varnothing,v)\), the queried vertex \(v\) may have \(k\le\Delta\) neighbors.
At the root, the ratio update~\eqref{eq:tree-hard-core} followed by the conversion \(r\mapsto (r-1)/(r+1)\) gives the mean of the required sign.
The resulting decoder in child coordinates \(\boldsymbol y=(y_{s_1},\ldots,y_{s_k})\) is
\begin{equation}\label{eq:decoder}
       D_k(\boldsymbol y)=\frac{\lambda\prod_i\sech^2y_i-1}{\lambda\prod_i\sech^2y_i+1}, \qquad p_{s_\star}=\frac{1+D_k(\boldsymbol y)}2.
\end{equation}
Both \(F_k\) and \(D_k\) extend holomorphically to a common complex neighborhood of the real cube.
In fact, on the polydisc of radius \(h=1/(10\Delta)\) about any point of \(K^k\), \[ |F_k|\le1+\lambda,\qquad |D_k|\le1.
\]
The elementary sector argument is given in
\Cref{lem:analytic} in \Cref{app:hc-coeff}.

Set \[ p_- =\frac{\lambda}{(1+\lambda)^\Delta+\lambda},\qquad p_+=\frac{\lambda}{1+\lambda},\qquad \zeta=\min\{p_-,1-p_+\}>0.
\]
At the local message approximations the decoded probability lies in \([p_-,p_+]\), so
\(|D_k(\hat{\boldsymbol y})|\le1-2\zeta\).
\Cref{app:hc-coeff} verifies polynomial-cost certified evaluation of the coefficients.
All analytic hypotheses of \Cref{lem:transfer} are therefore satisfied with \(q=1-\eta\).

\subsection{Local access and completion of the proof}\label{sec:hc-local}

Let \(\Lambda\) be the domain of \(\tau\) and \(O=\{u\in\Lambda:\tau(u)=1\}\).
The free graph after conditioning is \[ H=G[V\setminus(\Lambda\cup N_G(O))].
\]
Membership in \(H\) is determined by the pinning status of a vertex
and its at most \(\Delta\) neighbors: return a prescribed spin immediately, and return zero at an unpinned neighbor of an occupied pin.

Represent \(S\) by a stack, initially empty at \(s_\star\).
For a call to \(s_i\) in \eqref{eq:children}, append \(u,u_1,\ldots,u_{i-1}\) to obtain \(S_i\), then restore \(S\) on return.
Repeated calls to the same child use the same deletion set and independent random bits.
For a vertex in \(H\), a linear scan of the stack decides whether it belongs to \(H-S\).
At depth \(\ell\) its length is \(O_\Delta(\ell+1)\), and computing \(\hat y_s\) requires only a fixed-depth local exploration.
Hence the local-access cost per nonroot call is \(O_{\Delta,\lambda}(\ell+1)\).

\begin{proof}[Proof of \Cref{thm:main}]
       The recursion~\eqref{eq:recursion} has strictly decreasing graph size,
       and every child root has degree at most \(\Delta-1\).
       \Cref{lem:contraction} and the preceding approximation, analytic, arithmetic, and local-access bounds verify \Cref{lem:transfer}.
       At an unforced vertex, the lemma returns a sign \(X\) of mean \(D_k(\boldsymbol y)\) in constant expected time.
       By \eqref{eq:decoder}, the probability of returning spin \(1\) is \(\PP(X=+1)=\mu_{H,\lambda}(v)=\mu^\tau_{G,\lambda}(v)\).
       All bounds are uniform over graphs and feasible pinnings, and the same work bound controls the number of oracle queries.
\end{proof}

\section{Antiferromagnetic two-spin systems}\label{sec:two-spin}

We prove \Cref{thm:two-spin} for the parameter range in \Cref{def:uniqueness}.
Pinning a vertex changes the relative weights of the two spins at each neighbor.
To apply the contraction estimate after conditioning, we keep track of the edges along which those changes arose.

\subsection{Exact recursion with pinned incident edges}\label{sec:pin-states}

Fix a feasible pinning \(\tau\), and let \(H\) be the subgraph of \(G\) induced by the vertices outside its domain.
We extend the state \((S,u)\) of \Cref{alg:spin} to \(s=(S,u,\boldsymbol a,\boldsymbol b)\).
As before, \(S\) records the vertices deleted along the current branch and \(u\) is the vertex queried in \(H-S\).
For each remaining vertex \(w\), the counts \(a_w,b_w\) record incident edges whose other endpoint is treated as having spin \(1\) or \(0\), respectively.
For an unpinned query vertex \(v\), the root state is \(s_\star=(\varnothing,v,\boldsymbol a^\tau,\boldsymbol b^\tau)\), where \(a_w^\tau\) and \(b_w^\tau\) count the neighbors of \(w\) pinned by \(\tau\) to spin \(1\) and spin \(0\).
The weights of the pinned vertices and of edges between them contribute a common factor and cancel from the marginal.

In state \(s\), a configuration \(\sigma\) of \(H-S\) has probability proportional to \[ \beta^{m_1(\sigma)}\gamma^{m_0(\sigma)} \prod_{w\in V(H)\setminus S}\lambda^{\sigma_w}\beta^{a_w\sigma_w}\gamma^{b_w(1-\sigma_w)}, \] where \(m_i(\sigma)\) counts edges of \(H-S\) with both endpoints at spin \(i\).
Each remaining vertex satisfies the degree budget
\begin{equation}\label{eq:degree-budget}
       \deg_{H-S}(w)+a_w+b_w\le\Delta.
\end{equation}

Let \(p_s\) be the probability of spin \(1\) at \(u\) in this state and \(r_s=p_s/(1-p_s)\) its marginal ratio.
List the neighbors \(u_1,\ldots,u_k\) of \(u\) in \(H-S\) in the algorithm's fixed order, and write \(a=a_u\), \(b=b_u\).
For the \(i\)th child, delete \(u\) and retain all its neighbors, giving \[ S_i=S\cup\{u\},\qquad s_i=(S_i,u_i,\boldsymbol a^{(i)},\boldsymbol b^{(i)}).
\]
To obtain the child counts, restrict the parent counts to \(V(H)\setminus S_i\), then add one to the spin-\(1\) count at \(u_j\) for each \(j<i\) and one to the spin-\(0\) count at \(u_j\) for each \(j>i\).
The selected neighbor \(u_i\) inherits its counts without an increment.

\begin{lemma}\label{lem:two-rec}
       For these child states the pinned tree map~\eqref{eq:tree-pinned} gives
       \begin{equation}\label{eq:two-rec}
              r_s=T_{k,a,b}(r_{s_1},\ldots,r_{s_k}).
       \end{equation}
       Every child has fewer free vertices.
       Its distinguished vertex has degree budget at most \(\Delta-1\), while \eqref{eq:degree-budget} remains valid at every other vertex.
\end{lemma}
\begin{proof}
       After deleting \(u\), compare the partition functions with all incident neighbor factors corresponding to \(\sigma_u=1\) and to \(\sigma_u=0\).
       Switch these factors one at a time, in the specified order.
       At step \(i\), the preceding factors are included in \(\boldsymbol a^{(i)}\) and the subsequent factors in \(\boldsymbol b^{(i)}\).
       If \(Z_1,Z_0\) are the partition functions of \(s_i\) restricted to \(\sigma_{u_i}=1,0\), respectively, the ratio contributed by switching the omitted factor at \(u_i\) is \[ \frac{\beta Z_1+Z_0}{Z_1+\gamma Z_0} =h_0(Z_1/Z_0)=h_0(r_{s_i}).
       \]
       The activity of \(u\) and the incident pins recorded in \(a_u,b_u\) contribute
       \(\lambda\beta^a\gamma^{-b}\).
       Multiplying the switches gives exactly the factors of \(T_{k,a,b}\), proving \eqref{eq:two-rec}.

       Each nonselected neighbor loses one free edge and gains one pinned edge, preserving its budget.
       The selected neighbor \(u_i\) loses the edge with no replacement, reducing its budget by one.
       Since \(S_i=S\cup\{u\}\), the number of remaining vertices decreases by one in every child.
       For \(\beta>0\) all auxiliary state distributions have positive partition functions.
       For \(\beta=0\), the all-zero free configuration has positive weight in every such state.
       In this case \(a>0\) forces the queried spin, and hence its ratio, to zero.
\end{proof}

\subsection{Potential contraction, including inherited pins}
\label{sec:pinned-contraction}

Write \(y_s=\Phi(r_s)\) for the state message in the potential~\eqref{eq:general-potential}.
By \eqref{eq:tree-potential}, the graph identity~\eqref{eq:two-rec} becomes \(y_s=\FF_{k,a,b}(y_{s_1},\ldots,y_{s_k})\).
With \(m\) free children and no pins this is the map \(T_m\) of \eqref{eq:tree-ratio} in potential coordinates.
For every \(0<\delta'<\delta\), \Cref{def:uniqueness} gives \(|f_m'(\widehat r_m)|\le 1-\delta<1-\delta'\) for all \(1\le m<\Delta\).
Chen, Liu and Vigoda's quantitative form of the Li--Lu--Yin contraction~\cite[Thm.~6.2]{CLV23} therefore bounds the sum of the absolute partial derivatives of \(\FF_{m,0,0}\) by \(\sqrt{1-\delta'}\).
Letting \(\delta'\uparrow\delta\) gives
\begin{equation}\label{eq:LLY-bound}
       \sup_{\boldsymbol y\in\Phi((0,\infty))^m}
       \|\nabla\FF_{m,0,0}(\boldsymbol y)\|_1
       \le\sqrt{1-\delta},\qquad 1\le m<\Delta.
\end{equation}
This bound also holds for \(\gamma>1\).
By \eqref{eq:tree-pinned}, \(T_{k,a,b}\) is \(T_m\) with \(m=k+a+b\) and \(a+b\) inputs fixed at endpoints.
Fixing those coordinates drops their terms from the derivative sum in \eqref{eq:LLY-bound}.
Taking the endpoint limits gives the bound for the remaining coordinates, with zero gradient when \(k=0\).
Therefore
\begin{equation}\label{eq:pinned-contraction}
       \|\nabla\FF_{k,a,b}\|_1\le\sqrt{1-\delta}\le1-\delta/2
       \quad\text{whenever }k+a+b<\Delta.
\end{equation}
For \(\beta=0,a>0\), the message map is identically zero and the bound is immediate.

The degree budget thus lets us use the uniqueness hypothesis at the original field \(\lambda\) even when pinning changes the effective field to \(\lambda\beta^a\gamma^{-b}\).

Choose once and for all a positive rational \(\eta\le\min\{1/2,\delta/2\}\).
Such an \(\eta\) can also be certified directly from the rational parameters: each fixed point is an algebraic root of a fixed-degree polynomial, and the strict derivative inequalities can be tested to sufficient precision.

\subsection{Compact ranges, local message approximations, and decoding}

The choice of a compact message interval depends on whether a free vertex can be forced to have ratio zero.

\paragraph{Positive interactions: \(\beta>0\).}
For \(r\in[0,\infty]\), \(\beta\le h_0(r)\le1/\gamma\).
Since \(\beta<1\), the interval \[ A_*=\min\{1,\lambda\beta^\Delta\}>0,\qquad B_*=\max\{1,\lambda\max\{1,\gamma^{-1}\}^{\Delta}\},\qquad \mathcal R=[A_*,B_*] \] contains all free ratios in every state, and every \(T_{k,a,b}\) with \(k+a+b\le\Delta\) maps \(\mathcal R^k\) into \(\mathcal R\).
Set \(K=\Phi(\mathcal R)\).

To truncate \eqref{eq:two-rec}, initialize \(Q_0(s)=1\) and apply the same update to the depth-\(t\) child estimates,
\begin{equation}\label{eq:two-truncated}
       Q_{t+1}(s)=T_{k,a,b}(Q_t(s_1),\ldots,Q_t(s_k)).
\end{equation}
All these numbers are positive rationals in \(\mathcal R\).
For a nonroot state, \eqref{eq:pinned-contraction} yields \[ |\Phi(Q_L(s))-y_s| \le \operatorname{diam}(K)(1-\eta)^L.
\]
Choose \(L\ge1\) so that this bound is at most \(\rho^2\), for the fixed
radius in \Cref{lem:transfer}, and set \(\hat y_s=\Phi(Q_L(s))\).
At a state with no children, \(\hat y_s=y_s\).
A fixed depth entails only finitely many possible rational ratios.

The functions \(\Phi\) and its local inverse are real analytic on the relevant compact intervals.
Consequently the finite family of maps \(\FF_{k,a,b}\) has a common complex neighborhood and a uniform bound there.
For \(r=T_{k,a,b}(\Phi^{-1}(y_1),\ldots,\Phi^{-1}(y_k))\), the root decoder is
\begin{equation}\label{eq:two-spin-decoder}
       \DD_{k,a,b}(\boldsymbol y)=\frac{r-1}{r+1}.
\end{equation}
It is analytic on a common neighborhood as well.
Evaluating the decoder at the local message approximations gives a spin probability between \(A_* /(1+A_*)\) and \(B_* /(1+B_*)\).
Hence one may use \[ \zeta=\min\{A_* /(1+A_*),\,1/(1+B_*)\}>0.
\]
\Cref{app:effectivity} verifies that rational neighborhood
bounds and all coefficient coins are effective.

\paragraph{The hard-constraint endpoint: \(\beta=0\).}
A vertex with \(a>0\) is forced to spin zero.
At such a nonroot state the ratio is zero and \(\hat y_s=y_s=0\), so a fair sign has the required mean \(e_s=0\).
For all other states take \[ B_*=\lambda\max\{1,\gamma^{-1}\}^{\Delta},\qquad K=[0,2\arsinh\sqrt{B_*/\gamma}], \qquad Q_0(s)=0.
\]
With this initial value the updates~\eqref{eq:two-truncated} stay in \([0,B_*]\).
Choose a fixed \(L\ge1\) so that contraction bounds the potential error by \(\rho^2\), and again use \(\hat y_s=\Phi(Q_L(s))\).
At states with no children, \(\hat y_s=y_s\).
For an unforced vertex, substituting \(\Phi^{-1}(y)=\gamma\sinh^2(y/2)\) in \eqref{eq:tree-potential} yields
\begin{equation}\label{eq:zero-beta-map}
       \FF_{k,0,b}(\boldsymbol y)
       =2\arsinh\left(
       \sqrt{\lambda\gamma^{-(b+k+1)}}
       \prod_{i=1}^k\sech(y_i/2)\right).
\end{equation}
In particular it is analytic even at zero child messages.
In the decoder~\eqref{eq:two-spin-decoder} this substitution gives \(r=\lambda\gamma^{-(b+k)}\prod_i\sech^2(y_i/2)\).
Uniform complex bounds follow from the same sector argument as \Cref{lem:analytic}, over the finitely many pairs \((k,b)\).
For an unforced root, evaluating the ratio update at truncated child ratios in \([0,B_*]\) gives a value at least \[ A_*=\lambda\min\{1,\gamma^{-1},(B_*+\gamma)^{-1}\}^{\Delta}>0 \] and at most \(B_*\).
Thus the preceding choice of \(\zeta\) again works.
At a forced root the sampler returns spin zero directly.

\subsection{Implementation, proof, and consequences}

We obtain the initial counts \(a_w^\tau,b_w^\tau\) when \(w\) is encountered by querying the pinning status of its at most \(\Delta\) neighbors in \(G\).
A stack, empty at \(s_\star\), records the deletions in \(S\) and the increments to these initial counts.
To enter \(s_i\), push the deletion of \(u\) and the increments at \(u_j\) for \(j\ne i\).
Pop these entries on return to restore the parent state.
At depth \(\ell\), scanning the \(O_\Delta(\ell+1)\) stack entries suffices to test membership in \(S\) and recover the current counts from the initial ones.
Repeated calls to a child use this same update and fresh independent randomness.
Computing the local message approximation \(\hat y_s\) to depth \(L\) adds only a fixed number of stack entries and queries.
All graph overhead is \(O(\ell+1)\) per call for fixed parameters.
\Cref{app:effectivity} gives polynomial-time certified evaluation of the normalized coefficient means.

\begin{proof}[Proof of \Cref{thm:two-spin}]
       Return the prescribed spin at an originally pinned vertex.
       For an unpinned query vertex \(v\), start at \(s_\star=(\varnothing,v,\boldsymbol a^\tau,\boldsymbol b^\tau)\) as in \Cref{sec:pin-states}.
       If \(\beta=0\) and \(a_v^\tau>0\), return zero.
       \Cref{lem:two-rec} gives an exact recursion of decreasing rank.
       At every nonroot state the degree budget is at most \(\Delta-1\), so \eqref{eq:pinned-contraction} bounds the sum of the absolute partial derivatives by \(1-\eta\).
       The compact ranges, local message approximations, analytic bounds, and decoder margins were verified above, and coefficient effectivity is established in \Cref{app:effectivity}.
       \Cref{lem:transfer}, with \(q=1-\eta\), now supplies a sign of mean \(2\mu^\tau_{G,\beta,\gamma,\lambda}(v)-1\) with bounded expected work.
       Returning one when this sign is positive gives the required spin.
\end{proof}

\begin{corollary}\label{cor:joint}
       Under the assumptions of either sampler theorem, the spins on any specified list of \(m\) vertices can be sampled jointly and exactly in expected \(O(m)\) time, given constant-time access to a mutable pinning map.
       In particular, a full perfect sample on an explicit \(n\)-vertex bounded-degree graph can be generated in expected \(O(n)\) time.
\end{corollary}
\begin{proof}
       Sample the vertices successively, appending each sampled spin to the pinning.
       The resulting pinning remains feasible almost surely.
       Uniformity of the marginal cost and the chain rule prove the claim.
       For a full sample, an array indexed by the vertices implements the pinning map, with \(O(n)\) initialization.
\end{proof}

\section*{Acknowledgments}

We are grateful to Aditya Potukuchi, with whom we discussed an alternative approach to recursive marginal sampling.
Those discussions formed the seed of the method implemented here, which uses local message approximations and determines an appropriate correction.

We used publically released, proprietary AI models in the development of this paper.
These tools contributed significantly to the quantitative analysis of the algorithm and the technical details of fitting the higher-order terms of the Taylor expansion in the contraction gap.

\appendix
\section{Selecting a Taylor term and sampling its coefficient sign}
\label{sec:implementation}

In \Cref{alg:spin}, \(\mathsf{Sign}(s)\) draws a Taylor index \(\alpha\) with probability \(b_{s,\alpha}\), then draws a sign of mean \(a_{s,\alpha}/b_{s,\alpha}\) for its coefficient.
Here \(a_{s,\alpha}\) is the coefficient of \(\boldsymbol z^\alpha\) in \(g_s\).
At a nonroot state, evaluating the series~\eqref{eq:res-series} at the children's scaled errors gives the parent's scaled error \(e_s=(y_s-\hat y_s)/\rho\).
At the root the series is \(g_{s_\star}(\boldsymbol z)=D(\hat{\boldsymbol y}+\rho\boldsymbol z)\), whose value at those same inputs is \(2p_{s_\star}-1\).
In both cases \(\hat{\boldsymbol y}=(\hat y_{s_i})_{i=1}^k\) is the vector of local message approximations at the children.
We implement the two draws with fair bits under the hypotheses of \Cref{lem:transfer}.

\subsection{Selection probabilities and the expected number of child calls}

Set \(C_F=6M_F\Delta^2/h^2\) and choose a positive rational \(\rho\) satisfying \[ \rho\le\min\left\{\frac12,\frac{h}{2\Delta}, \frac{1-q}{2(3+C_F)},\frac{\zeta h}{4M_D\Delta}\right\}.
\]
Use the local message approximations from assumption~\ref{hyp:approximation} at accuracy \(\rho^2\).
At a terminal nonroot state they are exact, so \(\mathsf{Sign}(s)\) returns a fair sign.
At every other nonroot state, write \(j=|\alpha|\) and \(\binom{j}{\alpha}=j!
/\alpha!\). Choose the selection probabilities to satisfy
\begin{equation}\label{eq:majorants}
       b_{s,0}=2\rho,\qquad
       |a_{s,\mathbf e_i}|\le b_{s,\mathbf e_i}
       \le |a_{s,\mathbf e_i}|+\rho/\Delta,\qquad
       b_{s,\alpha}=\frac{M_F}{\rho}(\rho/h)^j\binom{j}{\alpha}
       \quad(j\ge2).
\end{equation}
The constant mass covers \(|a_{s,0}|\) by~\eqref{eq:three-bounds}.
The linear coefficients are the partial derivatives of \(F_s\) at \(\hat{\boldsymbol y}\), so their absolute values sum to at most \(q\) by assumption~\ref{hyp:contraction}.
To choose their masses, fix a dyadic step \(d=2^{-B}\le\rho/(4\Delta)\).
Using assumption~\ref{hyp:evaluation}, compute a rational upper bound on each absolute coefficient with excess at most \(d\), round it up to a multiple of \(d\), and add \(d\).
Every linear mass is at least \(d\), and the total added mass is at most \(3kd\le\rho\).

For \(j\ge2\), Cauchy's estimate from assumption~\ref{hyp:analyticity} gives \[ |a_{s,\alpha}| =\rho^{j-1}|[\boldsymbol w^\alpha]F_s(\hat{\boldsymbol y}+\boldsymbol w)| \le M_F\rho^{j-1}h^{-j}\le b_{s,\alpha}.
\]
Each selection of degree \(j\) requires \(j\) child calls.
Set \(x=k\rho/h\le1/2\).
Since \(\sum_{|\alpha|=j}\binom{j}{\alpha}=k^j\), terms of degree at least two have total probability \(B_{\rm tail}\) and contribute \(H_{\rm tail}\) expected calls, where
\begin{align}
       B_{\rm tail} & =\sum_{|\alpha|\ge2}b_{s,\alpha} =\frac{M_F}{\rho}\frac{x^2}{1-x},\label{eq:tail-mass} \\ H_{\rm tail} &=\sum_{|\alpha|\ge2}|\alpha|b_{s,\alpha} =\frac{M_F}{\rho}\frac{x^2(2-x)}{(1-x)^2}\le C_F\rho.
       \label{eq:tail-mean}
\end{align}
Here \((2-x)/(1-x)^2\le6\) for \(0\le x\le1/2\).
The constant term costs no child calls.
Adding the three contributions and using \(B_{\rm tail}\le H_{\rm tail}\) gives the two bounds in~\eqref{eq:budget}, \[ \sum_\alpha b_{s,\alpha}\le q+(3+C_F)\rho\le\kappa,\qquad \sum_\alpha|\alpha|b_{s,\alpha}\le q+(1+C_F)\rho\le\kappa, \qquad \kappa=\frac{1+q}{2}<1.
\]

At the root, the decoder margin in assumption~\ref{hyp:decoder-margin} gives \(|a_{s_\star,0}|\le1-2\zeta\).
Assign masses
\begin{equation}\label{eq:root-majorants}
       b_{s_\star,0}=1-\zeta,\qquad
       b_{s_\star,\alpha}=M_D(\rho/h)^j\binom{j}{\alpha}\quad(j\ge1).
\end{equation}
Cauchy's estimate for \(D\) gives \(|a_{s_\star,\alpha}|\le M_D(\rho/h)^j\) for \(j\ge1\).
With \(k\) now the number of children at the root, the nonconstant terms have mass \(M_Dx/(1-x)\le2M_D\Delta\rho/h\le\zeta/2\), which fits alongside the constant mass.
They require \(M_Dx/(1-x)^2\) expected child calls, uniformly bounded since \(x\le1/2\).

\subsection{Drawing the Taylor index}

At a nonroot state that reaches the term selection step, first draw from the finite list of rational masses for the constant term, the \(k\) linear terms, the tail~\eqref{eq:tail-mass}, and the unused outcome \(\bot\) of mass \(1-\sum_\alpha b_{s,\alpha}\).
At the root, the list consists of the constant term, the entire nonconstant tail, and \(\bot\).
In either case \(\mathsf{Sign}(s)\) returns a fair sign on \(\bot\).
If \(k=0\) the tail has zero mass, so even at an isolated root only the constant term and \(\bot\) can be drawn.

When the tail is selected, its smallest degree is \(m=2\) at a nonroot state and \(m=1\) at the root.
Draw its degree \(J\) with probability \(\PP(J=j\mid\text{tail selected})=(1-x)x^{j-m}\) for \(j\ge m\), then draw \(j\) independent uniform indices from \(\{1,\ldots,k\}\).
Let \(\alpha_i\) be the number of occurrences of \(i\).
Conditional on \(J=j\), the resulting index \(\alpha\) has probability \(\binom{j}{\alpha}k^{-j}\).
Multiplying by the tail mass and the probability of \(J=j\) gives exactly \(b_{s,\alpha}\) in~\eqref{eq:majorants} or~\eqref{eq:root-majorants}.
This draws one Taylor index without enumerating the series, and \(x\le1/2\) gives a uniform exponential tail for its degree.

\subsection{Drawing the coefficient sign}

For a selected nonroot index of degree \(j\ge2\), write \(f_\alpha=[\boldsymbol w^\alpha]F_s(\hat{\boldsymbol y}+\boldsymbol w)\).
Dividing \(a_{s,\alpha}=\rho^{j-1}f_\alpha\) by its selection probability gives the required mean
\begin{equation}\label{eq:normalized}
       \frac{a_{s,\alpha}}{b_{s,\alpha}}
       =\frac{\alpha!}{j!}\frac{h^j}{M_F}f_\alpha.
\end{equation}
At the root the same cancellation holds for every \(j\ge1\), with \(M_D\) and the coefficients of \(D\).
The rational factor in~\eqref{eq:normalized} has bit length polynomial in \(j\).
For the nonroot constant term the required mean is \((F_s(\hat{\boldsymbol y})-\hat y_s)/(2\rho^2)\), whose numerator is the difference covered by assumption~\ref{hyp:evaluation}.
The nonroot linear terms have selection probabilities at least \(d\), and the root constant term has selection probability \(1-\zeta\).
Thus the certified evaluations in assumption~\ref{hyp:evaluation} give the mean \(u=a_{s,\alpha}/b_{s,\alpha}\) to error \(2^{-t}\) in time polynomial in \(j+t\).

To draw the sign, compare a fresh uniform \(U\in[0,1]\), generated one fair bit at a time, with \((1+u)/2\).
After reading \(t\) bits, compare the interval they determine for \(U\) with a certified interval of width at most \(2^{-t-3}\) for \((1+u)/2\).
As soon as the intervals are disjoint, return \(+1\) if \(U\) lies below the threshold and \(-1\) otherwise.
An overlap requires \(U\) to lie within \(2^{-t}+2^{-t-3}\) of the threshold, an event of probability \(O(2^{-t})\) even at \(u=\pm1\).
The expected cost of the comparison is therefore polynomial in the selected degree \(j\).

The finite rational choices for the Taylor index can likewise be made by comparing fair bits with rational thresholds, including the repeated trials for the geometric degree and the uniform child indices.
Finally, for each \(i\), \(\mathsf{Sign}(s)\) multiplies the coefficient sign by the signs returned from \(\alpha_i\) independent calls to \(\mathsf{Sign}(s_i)\), as in \Cref{alg:spin}.
The exponential degree tail bounds the expected arithmetic work per call, and the bound on the expected number of child calls gives the generation estimate~\eqref{eq:generation-bound} used in \Cref{lem:transfer}.

\section{Analytic bounds and Taylor coefficients for the hard-core model}
\label{app:hc-coeff}

In \Cref{alg:spin}, \(\mathsf{Sign}(s)\) uses the hard-core message map \(F_k\) at a nonroot state and the decoder \(D_k\) at the root.
We verify the complex bounds in assumption~\ref{hyp:analyticity} of \Cref{lem:transfer} for these two maps, then show how to evaluate the Taylor coefficients required by assumption~\ref{hyp:evaluation} from the local message approximations of \Cref{sec:hc-analytic}.

\subsection{A uniform complex neighborhood}

\begin{lemma}\label{lem:analytic}
       Set \(h=1/(10\Delta)\), \(M_F=1+\lambda\), and \(M_D=1\).
       For \(0\le k\le\Delta\) and \(\boldsymbol x\in K^k\), the maps \(F_k\) in \eqref{eq:tree-hard-core} and \(D_k\) in \eqref{eq:decoder} are holomorphic on a neighborhood of the closed polydisc \(|z_i-x_i|\le h\).
       On that polydisc, \[ |F_k(\boldsymbol z)|\le M_F,\qquad |D_k(\boldsymbol z)|\le M_D.
       \]
       Consequently, for every multi-index \(\alpha\),
       \begin{equation}\label{eq:cauchy}
              \frac{|\partial^\alpha F_k(\boldsymbol x)|}{\alpha!}
              \le M_Fh^{-|\alpha|},\qquad
              \frac{|\partial^\alpha D_k(\boldsymbol x)|}{\alpha!}
              \le M_Dh^{-|\alpha|}.
       \end{equation}
\end{lemma}
\begin{proof}
       Both maps are functions of \(U=\sqrt\lambda\prod_i\sech z_i\), with \(F_k=\arsinh U\) and \(D_k=(U^2-1)/(U^2+1)\).
       For \(z=x+it\) with \(|t|\le h\), the real part of \(\cosh z\) is positive, \(|\cosh z|\ge\cos h\), and \(|\arg(\cosh z)|\le |t|\).
       Hence \[ |\arg U|\le kh\le1/10,\qquad |U|\le\sqrt\lambda\sec(h)^k\le2\sqrt\lambda.
       \]
       The last inequality follows, for example, from
       \(\log\sec h\le h^2\) for \(h\le1/2\).
       In particular \(\operatorname{Re}(U^2)>0\).
       The principal analytic branch satisfies \[ \arsinh U=\int_0^1\frac{U}{\sqrt{1+t^2U^2}}\,dt, \] so \(|\arsinh U|\le|U|\le2\sqrt\lambda\le M_F\).
       The function \((U^2-1)/(U^2+1)\) has modulus at most one when \(\operatorname{Re}(U^2)\ge0\).
       These observations also establish holomorphy, including a neighborhood of the closed polydisc.
       Cauchy's coefficient estimates give \eqref{eq:cauchy}.
\end{proof}

\subsection{Evaluating the selected Taylor coefficient}

Consider a call \(\mathsf{Sign}(s)\) at a state \(s=(S,u)\) of \Cref{sec:hc-recursion}, with children \(s_1,\ldots,s_k\).
The depth-\(L\) exploration of \Cref{sec:hc-analytic} gives \(q_i=Q_L(s_i)\) and hence \(\hat y_{s_i}=\arsinh\sqrt{q_i}\).
Write \(q_*=T_k(q_1,\ldots,q_k)\) for one application of the ratio update to these child approximations.
Since the depth and branching are bounded, the truncated ratios are drawn from a fixed finite set of rationals of bounded bit length.

At a nonroot state with children, the extra ratio update gives \(q_*=Q_{L+1}(s)\) and \(F_k(\hat{\boldsymbol y})=\arsinh\sqrt{q_*}\).
The parent approximation uses depth \(L\), giving \(\hat y_s=\arsinh\sqrt{Q_L(s)}\).
Thus the constant term of the scaled error series~\eqref{eq:res-series} is \[ a_{s,0}=\frac{\arsinh\sqrt{q_*}-\arsinh\sqrt{Q_L(s)}}{\rho}.
\]
The identity \(\arsinh\sqrt q=\log(\sqrt q+\sqrt{1+q})\) gives a certified evaluation in time polynomial in the requested precision, since the inputs and the factor \(1/\rho\) have bounded bit length.
At the root, the constant term \(a_{s_\star,0}=D_k(\hat{\boldsymbol y})=(q_*-1)/(q_*+1)\) is rational.
This also covers a root with no children.

For a nonroot state the linear coefficient \(a_{s,\mathbf e_i}\) is \(\partial_i F_k(\hat{\boldsymbol y})\).
The derivative computed in \Cref{lem:contraction} gives \[ a_{s,\mathbf e_i}=-\sqrt{\frac{q_*}{1+q_*}\frac{q_i}{1+q_i}}.
\]
Consequently the rational selection probabilities \(b_{s,\mathbf e_i}\) in \eqref{eq:majorants} require only certified square-root evaluations.

For a selected nonconstant term of degree \(j=|\alpha|\), expand the appropriate map at \(\hat{\boldsymbol y}\) through degree \(j\).
The addition formula gives
\begin{equation}\label{eq:formal-cosh}
       \cosh(\hat y_{s_i}+w_i)=\sqrt{1+q_i}\cosh w_i+\sqrt{q_i}\sinh w_i.
\end{equation}
Multiplying and inverting these series gives \(U(\boldsymbol w)=\sqrt\lambda\prod_i\sech(\hat y_{s_i}+w_i)\) and the decoder \(D_k(\hat{\boldsymbol y}+\boldsymbol w)=(U^2-1)/(U^2+1)\).
For \(F_k(\hat{\boldsymbol y}+\boldsymbol w)=\arsinh U\), choose any \(i\) with \(\alpha_i>0\).
Its coefficient at \(\alpha\) is \[ \frac{1}{\alpha_i}[\boldsymbol w^{\alpha-\mathbf e_i}] \frac{\partial_{w_i}U}{\sqrt{1+U^2}}, \] where \(1+U^2\) has positive rational constant term \(1+q_*\).

There are \(\binom{j+k}{k}\) monomials through degree \(j\), so the truncated series operations use polynomially many arithmetic operations for fixed \(k\).
They take place in a field generated by a bounded number of square roots of rationals of bounded bit length.
Factoring out the nonzero constant before each reciprocal or inverse square root reduces the expansion to a truncated geometric or binomial series.
At fixed expression depth, the resulting products have common denominators dividing powers of a fixed integer and of \(j!
\), with exponents polynomial in \(j\).
Each numerator sums at most \(\exp(\poly(j))\) products of polynomial bit length, so it too has polynomial bit length.
The coefficient can therefore be evaluated with certified absolute error \(2^{-t}\) in time polynomial in \(j+t\).
By \eqref{eq:normalized}, the same bound applies to the coefficient sign mean \(a_{s,\alpha}/b_{s,\alpha}\) used by \(\mathsf{Sign}(s)\).

\section{Analytic bounds and Taylor coefficients for two-spin systems}
\label{app:effectivity}

At a state \(s=(S,u,\boldsymbol a,\boldsymbol b)\) of \Cref{sec:pin-states}, the \(k\) children of \(u\) and its pin counts \(a=a_u\), \(b=b_u\) determine the map used by the sampler.
At a nonroot state this is \(F_s=\FF_{k,a,b}\) from~\eqref{eq:tree-potential}, and at the root it is \(D=\DD_{k,a,b}\) from~\eqref{eq:two-spin-decoder}.
We verify the complex bounds in assumption~\ref{hyp:analyticity} of \Cref{lem:transfer} for these maps, then show how to evaluate the Taylor coefficients at the local message approximations as required by~\ref{hyp:evaluation}.

\subsection{A uniform complex neighborhood}

Suppose first that \(\beta>0\), and recall \(K=\Phi(\mathcal R)\) for the ratio interval \(\mathcal R=[A_*,B_*]\) in \Cref{sec:two-spin}.
By~\eqref{eq:general-potential}, \(\Phi'(r)=P(r)^{-1/2}\), where \(P(r)=r(\beta r+1)(r+\gamma)\).
Choose a rational \(d>0\) such that the closed \(d\)-neighborhood of \(\mathcal R\) lies in the right half-plane.
There the positive-real branches of \(\sqrt P\) and \(1/\sqrt P\) extend holomorphically, and integrating \(1/\sqrt P\) from \(1\) gives the extension of \(\Phi\).
The bounds on \(|r|\) and the distances to the zeros \(0,-1/\beta,-\gamma\) give rational upper bounds \(B_1,B_2\) for \(|\sqrt P|\) and \(|(\sqrt P)'|\) on this neighborhood.

For \(x\in\mathcal R\), writing the inverse potential at \(\Phi(x)\) as \(\psi_x(w)=\Phi^{-1}(\Phi(x)+w)\) gives \[ \psi_x'(w)=\sqrt{P(\psi_x(w))},\qquad \psi_x(0)=x.
\]
Choose a rational \(h_1>0\) with \(h_1B_1<d/2\) and \(h_1B_2<1/2\).
On the radius-\(h_1\) disc, Picard iteration stays within distance \(d/2\) of \(x\) and is contractive.
This gives a holomorphic inverse for every real center and the bound \(|\psi_x(w)-x|\le B_1|w|\).

The real update \(T_{k,a,b}\) maps \(\mathcal R^k\) into \(\mathcal R\).
Its denominators \(r_i+\gamma\) stay bounded away from zero on the chosen neighborhood, so its first derivatives have computable uniform bounds there.
There are finitely many triples \(k+a+b\le\Delta\).
We can therefore choose a single rational \(0<h<h_1\) small enough that applying any \(T_{k,a,b}\) to the perturbed ratios \(\psi_{x_i}(w_i)\) stays within distance \(d/2\) of its real output for \(|w_i|\le h\).
Composing with \(\Phi\) or with \(r\mapsto(r-1)/(r+1)\) gives \(\FF_{k,a,b}\) or \(\DD_{k,a,b}\) on a neighborhood of the closed polydisc.
A bound on \(|\Phi'|\) and the distance from \(1\) bounds \(|\Phi|\) there, and the positive real part of \(r\) bounds the decoder in modulus by one.
Thus the rational bounds \(h,M_F,M_D\) in~\ref{hyp:analyticity} can be chosen uniformly.

When \(\beta=0\) and \(a=0\), set \[ U(\boldsymbol y)=\sqrt{\lambda\gamma^{-(b+k+1)}}\prod_{i=1}^k\sech(y_i/2).
\]
By~\eqref{eq:zero-beta-map} and~\eqref{eq:two-spin-decoder} the message map is \(2\arsinh U\) and the decoder is \((\gamma U^2-1)/(\gamma U^2+1)\).
The sector estimate in the proof of \Cref{lem:analytic}, applied at \(y_i/2\), bounds \(|U|\) and gives \(\operatorname{Re}(U^2)>0\) on the same radius-\(h\) polydiscs as in that lemma.
This gives rational modulus bounds uniformly over the finitely many pairs \((k,b)\), including at zero child messages.
For \(a>0\) the queried spin is forced to zero and the message map is constant.

\subsection{Evaluating the selected Taylor coefficient}

For the child states \(s_1,\ldots,s_k\), compute the depth-\(L\) ratios \(q_i=Q_L(s_i)\) from~\eqref{eq:two-truncated}.
These are the exact rational inputs specifying the local message approximations \(\hat y_{s_i}=\Phi(q_i)\).
Write \(q_*=T_{k,a,b}(q_1,\ldots,q_k)\) for the parent ratio after one update of these child approximations.
The fixed depth and degree bound give only finitely many possible values for \(q_i\) and \(q_*\), so their bit lengths are uniformly bounded.

For \(\beta>0\), expand the perturbed parent ratio \[ r(\boldsymbol w)=T_{k,a,b}\bigl(\psi_{q_1}(w_1),\ldots,\psi_{q_k}(w_k)\bigr), \qquad r(\boldsymbol 0)=q_*.
\]
The Taylor coefficients of the decoder follow by expanding \((r-1)/(r+1)\).
For a nonconstant coefficient of the message map, choose \(i\) with \(\alpha_i>0\).
The chain rule and~\eqref{eq:general-potential} give \[ [\boldsymbol w^\alpha]\Phi(r(\boldsymbol w)) =\frac{1}{\alpha_i}[\boldsymbol w^{\alpha-\mathbf e_i}] \frac{\partial_{w_i}r(\boldsymbol w)}{\sqrt{P(r(\boldsymbol w))}} .
\]
Only the nonroot constant term of~\eqref{eq:res-series} requires a value of the potential itself.
The parent approximation uses \(Q_L(s)\), while applying the message map at the child approximations uses \(q_*=Q_{L+1}(s)\).
Hence \[ a_{s,0}=\frac{\Phi(q_*)-\Phi(Q_L(s))}{\rho} =\frac{1}{\rho}\int_{Q_L(s)}^{q_*}\frac{dx}{\sqrt{P(x)}}.
\]
Subdivide the interval between the two endpoints into a fixed number of rational pieces of length less than \(d/2\).
On each piece the Taylor series of \(1/\sqrt P\) about an endpoint converges with a uniform geometric tail by the radius-\(d\) bound above.
Termwise integration to \(O(t+1)\) terms then gives certified error \(2^{-t}\) in polynomial time, including the fixed factor \(1/\rho\).
At the root the constant coefficient is the rational number \((q_*-1)/(q_*+1)\).

To bound the cost for total degree \(j\), let \(\mathcal L=\sqrt{P(r)}\,d/dr\).
The inverse equation gives \(\psi_{q_i}^{(m)}(0)=(\mathcal L^{m-1}\sqrt P)(q_i)\) for \(m\ge1\).
Because \(P\) is a fixed cubic, successive expressions alternate between a polynomial and \(\sqrt P\) times a polynomial.
Their degrees are \(O(m)\), and differentiation and multiplication by fixed polynomials give rational coefficients of bit length polynomial in \(m\).
Division by \(m!
\) gives the inverse series coefficients through degree \(j\).
The remaining operations use at most \(k+1\) square roots of positive rationals, namely those of \(P(q_1),\ldots,P(q_k),P(q_*)\).
There are \(\binom{j+k}{k}\) monomials through degree \(j\).
Factoring out each nonzero constant term reduces reciprocals and inverse square roots to truncated geometric and binomial series, as in \Cref{app:hc-coeff}.
For fixed \(k\) these operations take polynomial time and use coefficients of polynomial bit length in the resulting bounded-degree number field.
Evaluating the radicals to obtain error \(2^{-t}\) therefore costs \(\poly(j+t)\) bit operations.

For \(\beta=0\) at an unforced state, the same calculation as in \Cref{app:hc-coeff} applies directly to \(U\).
Indeed, \(\hat y_{s_i}=2\arsinh\sqrt{q_i/\gamma}\) gives \[ \cosh((\hat y_{s_i}+w_i)/2) =\sqrt{1+q_i/\gamma}\cosh(w_i/2)+\sqrt{q_i/\gamma}\sinh(w_i/2).
\]
This identity also holds at \(q_i=0\).
Taking reciprocals and multiplying yields the series for \(U\), from which the rational decoder in \(U^2\) and the derivative \(2\,\partial_{w_i}U/\sqrt{1+U^2}\) give the decoder and nonconstant message coefficients with the same bit bound.
The nonroot constant coefficient uses \(\Phi(q)=2\arsinh\sqrt{q/\gamma}\), computable with certified square roots and logarithms.
At a forced nonroot state \(e_s=0\), so the sampler returns a fair sign.
At a forced root it returns spin zero directly.

For \(j=|\alpha|\ge1\), substituting \(\boldsymbol w=\rho\boldsymbol z\) in these expansions gives the coefficient \(a_{s,\alpha}\) used by the sampler.
The nonroot message coefficient is multiplied by \(\rho^{j-1}\) in~\eqref{eq:res-series}, and the root decoder coefficient by \(\rho^j\).
For the selected term, \Cref{sec:implementation} computes the mean \(a_{s,\alpha}/b_{s,\alpha}\) of the coefficient sign from these same evaluations.
The factors \(h^j\alpha!
/j!\) in~\eqref{eq:normalized} require only polynomially many additional bits, so the cost remains \(\poly(j+t)\).

\printbibliography
\end{document}